\documentclass[journal,draftcls,onecolumn,twoside]{IEEEtran}
\usepackage{amsmath,amssymb,amsthm,graphicx,cite,tikz,hyperref}
\hypersetup{hidelinks}
\newtheorem{theorem}{Theorem}
\newtheorem{lemma}[theorem]{Lemma}
\newtheorem{corollary}[theorem]{Corollary}
\newtheorem{proposition}[theorem]{Proposition}

\newcommand{\MET}{\operatorname{MET}}

\newcommand{\Aut}{\operatorname{Aut}}

\newcommand{\ind}{\mathbf 1}

\newcommand{\cross}{\mathrm{cross}}

\newcommand{\old}{\mathrm{old}}
\newcommand{\all}{\mathrm{all}}

\title{\fontsize{21}{25}\selectfont A Transcript Inequality and a Contraction Bound\\for Undirected Multiple-Unicast Networks}
\author{Sirui~Liu,~\IEEEmembership{Student Member,~IEEE,}
        Zongpeng~Li,~\IEEEmembership{Senior Member,~IEEE,}
        and~Baochun~Li,~\IEEEmembership{Fellow,~IEEE}%
\thanks{Corresponding author: Zongpeng Li.}
\thanks{Sirui Liu is with Institute for Network Sciences \& Cyberspace, Tsinghua University, Beijing, China, and also with Quan Cheng Laboratory, Shandong, China (email: liu-sr24@mails.tsinghua.edu.cn).}
\thanks{Zongpeng Li is with Quan Cheng Laboratory, Shandong, China, and also with Institute for Network Sciences \& Cyberspace, Tsinghua University, Beijing, China (email: zongpeng@tsinghua.edu.cn).}
\thanks{Baochun Li is with the Department of Electrical and Computer Engineering, University of Toronto, Toronto, ON, Canada (email: bli@ece.toronto.edu).}}
\ifCLASSOPTIONdraftcls
  \IEEEaftertitletext{\vspace{-30pt}}
\fi

\begin{document}
\maketitle
\begin{abstract}
Network coding allows intermediate nodes to combine received messages before transmission. The multiple-unicast conjecture asserted that coding offers no throughput advantage over fractional routing in undirected multiple-unicast networks. Recent counterexamples refuted the conjecture but left open which networks admit a coding advantage and which have identical coding and routing capacity regions. We develop two information-theoretic tools to compare coding and routing costs at the same rates. The \textbf{transcript inequality} uses the order of transmissions to lower-bound communication cost and gives a unified derivation of the input--output, crypto, and informational dominance inequalities. The \textbf{contraction bound} lower-bounds the communication cost of the original network by combining known bounds for smaller networks obtained by merging nodes. It recovers the cut-set bound, the partition bound, the bound of Yin et al.\ for two edge-disjoint cuts, and the lower bound we previously derived using metric packing. Together, these tools establish that coding and fractional routing have identical capacity regions in networks with at most eight coding nodes and arbitrarily many forwarding nodes. We formalize both tools, this proof, and a cost lower bound on the 16-node graph $\Gamma_{3,3}$ in Lean~4. We thereby reprove Cai and Chen's result that fractional routing is optimal for demand graphs of matching number at most two. Under this condition, we further prove that for nonnegative integer capacities and demands, coding is feasible if and only if all demands can be routed with path rates in multiples of $1/4$.
\end{abstract}
\section{Introduction}
\begin{figure}[tbp]
\centering
\def\codinglabel{Coding}
\def\routinglabel{Fractional routing}
\begin{tikzpicture}[
  vertex/.style={circle,draw=black!70,fill=white,minimum size=6mm,inner sep=0pt},
  coding/.style={->,>=stealth,line width=.65pt,shorten >=1pt},
  flowone/.style={->,>=stealth,blue!75!black,line width=.9pt,shorten >=1pt},
  flowtwo/.style={->,>=stealth,orange!85!black,dashed,line width=.9pt,shorten >=1pt},
  every node/.style={font=\small}]
\begin{scope}
  \node[vertex] (a1) at (-1.65,1.45) {$s_1$};
  \node[vertex] (a2) at (1.65,1.45) {$s_2$};
  \node[vertex] (au) at (0,.60) {$u$};
  \node[vertex] (av) at (0,-.60) {$v$};
  \node[vertex] (b2) at (-1.65,-1.45) {$t_2$};
  \node[vertex] (b1) at (1.65,-1.45) {$t_1$};
  \draw[coding] (a1) -- node[above right,inner sep=2pt] {$x$} (au);
  \draw[coding] (a2) -- node[above left,inner sep=2pt] {$y$} (au);
  \draw[coding,line width=1pt] (au) -- node[right,inner sep=3pt] {$x\oplus y$} (av);
  \draw[coding] (av) -- node[below,sloped,inner sep=2pt] {$x\oplus y$} (b2);
  \draw[coding] (av) -- node[below,sloped,inner sep=2pt] {$x\oplus y$} (b1);
  \draw[coding] (a1) -- node[left,inner sep=3pt] {$x$} (b2);
  \draw[coding] (a2) -- node[right,inner sep=3pt] {$y$} (b1);
  \node at (0,-2.12) {(a) \codinglabel};
\end{scope}
\begin{scope}[xshift=6.3cm]
  \node[vertex] (c1) at (-1.65,1.45) {$s_1$};
  \node[vertex] (c2) at (1.65,1.45) {$s_2$};
  \node[vertex] (cu) at (0,.60) {$u$};
  \node[vertex] (cv) at (0,-.60) {$v$};
  \node[vertex] (d2) at (-1.65,-1.45) {$t_2$};
  \node[vertex] (d1) at (1.65,-1.45) {$t_1$};
  \draw[black!25] (c1)--(cu)--(c2)--(d1)--(cv)--(d2)--(c1);
  \draw[black!25] (cu)--(cv);
  \draw[flowone] (c1) to[bend left=10] (cu);
  \draw[flowone] (cu) to[bend left=10] (c2);
  \draw[flowone] (c2) to[bend left=7] (d1);
  \draw[flowone] (c1) to[bend left=7] (d2);
  \draw[flowone] (d2) to[bend left=10] (cv);
  \draw[flowone] (cv) to[bend left=10] (d1);
  \draw[flowtwo] (c2) to[bend left=10] (cu);
  \draw[flowtwo] (cu) to[bend left=10] (c1);
  \draw[flowtwo] (c1) to[bend right=7] (d2);
  \draw[flowtwo] (c2) to[bend right=7] (d1);
  \draw[flowtwo] (d1) to[bend left=10] (cv);
  \draw[flowtwo] (cv) to[bend left=10] (d2);
  \node at (0,-2.12) {(b) \routinglabel};
\end{scope}
\end{tikzpicture}
\caption{Coding and fractional routing on the same undirected unit-capacity network, adapted from Liu et al.~\cite[Fig.~1]{liu2026metric} based on the example of Li and Li~\cite{lili}. Arrows indicate transmission directions, not fixed edge orientations. Both solutions give unit rate to each session $s_i\to t_i$. (a) Sources $s_1$ and $s_2$ hold independent bits $x$ and $y$. Node $u$ sends $x\oplus y$ to $v$, which forwards it to both destinations. $\oplus$ denotes addition modulo two. (b) Each message is split equally between two paths. Solid blue and dashed orange arrows represent the first and second sessions, respectively. Each arrow carries rate $1/2$. Every outer edge has total load one, and the middle edge is unused.}
\label{fig:coding-routing}
\end{figure}
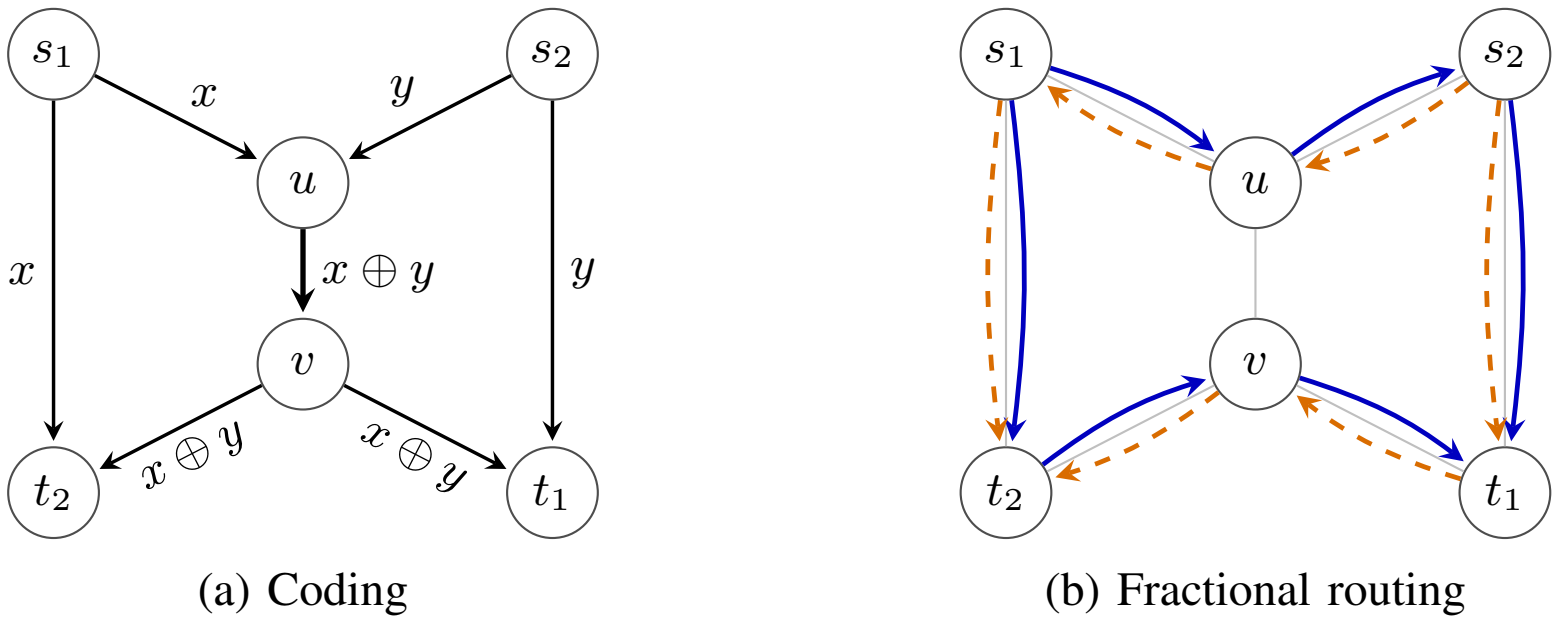

In a multiple-unicast network, each session carries an independent message from a source to a specified destination. Fractional routing allows nodes only to split and forward messages, whereas network coding also allows intermediate nodes to combine messages from different sessions before forwarding them~\cite{ahlswede2000}. A single coded symbol can thus help several destinations decode their messages. For example, in the unit-capacity network in Fig.~\ref{fig:coding-routing}(a), each destination receives the bit intended for the other. Sending the exclusive-or of the two bits over the middle edge then allows both destinations to recover their own bits. If each edge could carry traffic only in the direction of its arrow, the two sessions would have to share the middle edge under routing and could not both achieve unit rate. In an undirected network, however, the two directions of each edge share its capacity. The fractional routing in Fig.~\ref{fig:coding-routing}(b) splits each message equally between the two outer paths, achieving unit rate for both sessions without using the middle edge. %
In 2004, Li and Li~\cite[Sec.~3.2]{lili} and, independently, Harvey et al.~\cite[Conjecture~1]{hkl2004} posed the multiple-unicast conjecture. In its capacity-region formulation, it asserts that network coding and fractional routing have the same \emph{capacity region} in every undirected multiple-unicast network. For fixed edge capacities, the capacity region consists of all simultaneously achievable rate vectors and their limits. More than two decades later, Zhang et al.~\cite{zhang2026} and Braverman and He~\cite{braverman2026} independently constructed counterexamples. Zhang showed that coding can outperform fractional routing on a network with just 15 nodes~\cite{zhang2026compact} and on a planar network with 25 nodes~\cite{zhang2026planar}.

These counterexamples disprove the conjecture in general, but it remains open which undirected multiple-unicast networks admit a coding advantage and which have identical coding and routing capacity regions. Li and Li~\cite[Sec.~3.2]{lili} formulated the conjecture in terms of communication cost. Fix the network topology and the source and destination of each session. Remove the capacity constraints and assign each edge a nonnegative price for transmitting one bit. The two capacity regions coincide for every assignment of edge capacities if and only if, for every assignment of nonnegative edge prices, the total communication cost of any coding scheme is at least the minimum cost of fractional routing at the same rate vector~\cite[Theorem~1]{liu2026metric}. This minimum is the sum, over all sessions, of the session rate times the shortest-path distance from its source to its destination.

By this equivalence, proving that fractional routing is optimal requires a sufficiently tight lower bound on communication cost for every choice of nonnegative edge prices. Divide the nodes into two sets. The edges joining them form a cut. The \emph{cut-set bound} states that the total rate across the cut must be at least the sum of the rates of all sessions with endpoints on opposite sides~\cite[Corollary~25 and Sec.~X-A]{harvey2006}. If both endpoints lie on the same side, the bound ignores that session even when every path between them crosses to the other side and back. Even together, all cut constraints can fall short of the minimum routing cost~\cite[Fig.~4]{lili}. The \emph{partition bound} of Qureshi and Thakor~\cite{qureshi2022} accounts for such round trips. They partition the nodes into blocks with no edges inside any block. Every path between two nodes in the same block must leave the block and return, taking at least two hops. This requirement also limits the choice of partition. Suppose two destinations are each two hops from a common source. If the destinations are adjacent, they must lie in different blocks, so at most one can share a block with the source. Every partition thus counts only one hop for at least one session that requires two. Moreover, the original partition bound assigns equal prices to all edges and counts only two hops even when two nodes in the same block are three or more hops apart. To obtain tighter lower bounds on communication cost for arbitrary nonnegative edge prices, we develop two information-theoretic tools that apply to undirected networks of any size.

Our first tool is the \emph{transcript inequality}. The transcript of an edge lists the symbols transmitted in both directions in chronological order. The transcript of a node similarly lists the symbols it sends and receives. The entropy of each edge transcript lower-bounds the number of bits transmitted over that edge. How much can we infer about the sum of these entropies from the way nodes communicate? Each transmission appears in the transcripts of both endpoints, yet the sender can generate its symbol only from its initial messages and earlier receptions. Inspired by the analysis of three-party protocols by Data et al.~\cite[proof of Lemma~6]{data2016}, we use this order to quantify how much information the node transcripts have in common. The sum of their entropies is at least their joint entropy plus the total new information that the transmissions convey to their receivers.

This argument applies even when we select only some transmissions and use other observations at the nodes, provided that the observations at each endpoint suffice to recover the selected symbol. In a network with unit edge prices it lets us count at least two hops simultaneously for every session with nonadjacent endpoints (Section~\ref{sec:twosteps}). It also gives a common derivation of the input--output and crypto inequalities of Jain et al.~\cite{jain2006} and, using the characterization by Yin et al.~\cite[Theorem~4]{yin2018}, the informational dominance inequality of Harvey et al.~\cite{harvey2006} (Corollaries~\ref{cor:io}--\ref{cor:dom}).

Our second tool is the \emph{contraction bound} (Theorem~\ref{thm:contraction}). To bound the total communication cost, we can first partition the nodes into groups and consider only communication between groups. If nodes in each group can share information at no cost, we can treat the entire group as a single node. Merging each group into one node and retaining the edges between groups gives the \emph{contracted graph}. If the retained edges keep their original prices, simulating a coding scheme on this graph costs exactly as much as its transmissions between groups. Thus a cost lower bound on the contracted graph also applies to those transmissions.

Changing the partition lets us account for transmissions within the original groups. If two contracted graphs retain an edge at its original price, adding their lower bounds can count the same transmission twice. We use conditional entropies of transcripts to account for this overlap when combining the bounds for arbitrary nonnegative edge prices. For a fixed combination, we compute the session contributions by solving one minimum cut problem per session.

The contraction bound gives a unified derivation of the cut-set bound, the partition bound, the inequality of Yin et al.~\cite[Theorem~1]{yin2018} for two edge-disjoint cuts (Appendix~\ref{sec:knownbounds}), and our earlier communication cost lower bound from metric packing~\cite[Theorem~3]{liu2026metric} (Section~\ref{sec:packing}).

\emph{Two applications.} Using these two tools, we first examine the role of network size by bounding the minimum number of coding nodes required for a coding advantage. We call all sources, all destinations, and all intermediate nodes allowed to encode or decode \emph{coding nodes}. Any number of other nodes may forward symbols unchanged without copying them. Yin et al.~\cite[Corollary~4]{yin2018} proved that network coding and fractional routing have the same capacity region in undirected networks with at most six coding nodes. We gave another proof in our earlier work~\cite[Theorem~7]{liu2026metric}. Combining the transcript inequality and the contraction bound, we extend this result to networks with at most eight coding nodes (Theorem~\ref{thm:main}).

We first prove that fractional routing remains optimal with seven coding nodes. For any nonnegative edge prices, we must show that every coding scheme costs at least as much as the cheapest fractional routing scheme achieving the same rate vector. Since forwarding nodes neither modify nor copy symbols, we can connect each pair of coding nodes by a direct edge priced at their shortest-path distance in the original network. It therefore suffices to compare costs on the resulting complete graph of seven coding nodes. Following our earlier proof for six nodes~\cite[Theorem~7 and its proof]{liu2026metric}, we use the extreme-ray decomposition of the seven-point metric cone to reduce the comparison to finitely many price assignments.

For some of these assignments, two nodes are equidistant from each of the other five nodes. Merging the two nodes preserves all distances except the distance between them. The six-node result thus gives a cost lower bound that counts every session at its shortest-path distance except for sessions between the two merged nodes. To account for these sessions, we return to the original network, keep the two nodes separate, and merge the other five into one. The resulting three-node network preserves the distance between the two nodes. Combining the lower bounds on the six-node and three-node networks via the contraction bound gives exactly the minimum routing cost on the original seven-node network.

For the remaining price assignments, we apply the transcript inequality directly to the seven-node network. The session messages are independent, and each destination must be able to decode the messages intended for it. Combining these conditions with the transcript inequality gives constraints on how much information the edges must carry. We use these constraints to prove the required cost lower bound. Once we have proved routing optimality for seven coding nodes, we use the same argument to extend the result to eight.

This computer-assisted proof raises the lower bound on the number of coding nodes required for a coding advantage from 7 to 9. Combining this lower bound with the two counterexamples above places the minimum number of coding nodes between 9 and 15 in general~\cite{zhang2026compact} and between 9 and 25 for planar supply graphs~\cite{zhang2026planar}, with both intervals inclusive.

We formalize the proof of the eight-node theorem in Lean~4~\cite{lean4}, including the transcript inequality and the general contraction bound. The Lean kernel checks the cost bound for each of the 3,964 metric representatives on seven and eight nodes. The formal proof then derives a fractional routing in the original network for every rate vector achievable by coding. Appendix~\ref{app:artifact} describes the proof and identifies the external results it uses.

Even when network size is unrestricted, the way sessions share endpoints can rule out a coding advantage. The \emph{demand graph} has all sources and destinations as vertices, with an undirected edge joining each pair of vertices that are endpoints of a session. Its \emph{matching number} is the maximum number of edges with pairwise disjoint endpoints. This number is at most two if and only if no three sessions have pairwise disjoint endpoints. For demand graphs of matching number at most two, our earlier work~\cite[Theorem~8 and its proof]{liu2026metric} reduced the equality of the two capacity regions to a communication cost lower bound on the 16-node bipartite graph $\Gamma_{3,3}$ of Section~\ref{sec:gamma} with unit edge prices. Building on this reduction, Cai and Chen~\cite{cai2026} proved routing optimality by bounding communication in each direction separately. We use the transcript inequality to bound the total cost directly, counting both directions of each undirected edge together. This bound on $\Gamma_{3,3}$ (Theorem~\ref{thm:gamma}), which we formalize in Lean~4, gives a new proof of their result (Theorem~\ref{thm:matching}).

Under the same condition, we further study how finely fractional routing must split the flow. The three-commodity example of Lomonosov~\cite{lomonosov1985} shows that for any demand graph of matching number at least three, even with integer edge capacities and session demands, no fixed positive integer $k$ guarantees a $1/k$-integral routing whenever fractional routing is feasible~\cite[Sec.~1]{hirai2012fractionality}. For demand graphs of matching number at most two, however, earlier results~\cite{hirai2012fractionality,liliu2026multiflows} imply that with nonnegative integer edge capacities and session demands, any feasible fractional routing can be replaced by a \emph{quarter-integral routing}, in which every path rate is a multiple of $1/4$. Combining this fact with Theorem~\ref{thm:matching}, we prove that under these assumptions, network coding is feasible if and only if a quarter-integral routing can meet all demands (Corollary~\ref{cor:quarter}).

We summarize our contributions below.
\begin{enumerate}
\setlength{\itemsep}{0.35\baselineskip plus 0.15\baselineskip minus 0.10\baselineskip}
\item We introduce the \textbf{transcript inequality} (Lemma~\ref{lem:records}). For the node transcripts of a given communication protocol, entropy subadditivity guarantees that the sum of their entropies is at least their joint entropy. We strengthen this inequality by using the order of transmissions to show that the difference is at least the total new information the transmissions convey to their receivers. This result quantifies the relationship between information transfer and statistical dependence among the parties' local observations in interactive multiparty communication. It gives a unified derivation of the input--output, crypto, and informational dominance inequalities in network coding.

\item We introduce the \textbf{contraction bound} (Theorem~\ref{thm:contraction}). If several nodes can share information at no cost, we can merge them into a single node. We call the resulting graph a contracted graph. The contraction bound gives a general method for combining communication cost lower bounds on several contracted graphs into a lower bound on the original network. For example, when all edges have unit price, both graphs in Fig.~\ref{fig:twographs} can charge the full price on every edge of the cut. To account for this overlap, we add the two lower bounds and subtract one unit of cost per bit of each session with endpoints on opposite sides of the cut. The contraction bound imposes no restriction on how the lower bounds on the contracted graphs are proved, so it can use existing cost bounds and results on the optimality of fractional routing directly. For a fixed combination, one minimum cut computation per session determines its maximum contribution to the bound. The contraction bound gives a unified derivation of the cut-set and partition bounds, the inequality of Yin et al.\ for two edge-disjoint cuts, and our earlier communication cost lower bound from metric packing.

\item We prove that network coding and fractional routing have identical capacity regions in undirected networks with \textbf{at most eight coding nodes} and arbitrarily many forwarding nodes (Theorem~\ref{thm:main}).

\item For \textbf{demand graphs of matching number at most two}, we give a new proof of routing optimality. We also prove that, for such graphs with nonnegative integer capacities and demands, coding is feasible if and only if quarter-integral routing is feasible (Theorem~\ref{thm:matching} and Corollary~\ref{cor:quarter}).
\end{enumerate}

\section{Related Work}\label{sec:related}
\subsection{The Coding Advantage in Undirected Networks}
Since Li and Li~\cite{lili} and Harvey et al.~\cite[Conjecture~1]{hkl2004} independently proposed the multiple-unicast conjecture in 2004, researchers have established it for a range of undirected networks with restrictions on the topology, terminal placement, or demands~\cite{liu2026metric,harvey2006,qureshi2022,jain2006,yin2018,liu2026session}. For example, routing attains the partition bound for certain asymmetric demands on layered networks~\cite{vamsi2025}. Researchers have also developed methods for reducing networks and decomposing sets of sessions~\cite{liu2026metric,yin2018,liu2026session,liu2026interaction}. Meanwhile, Braverman et al.~\cite{bgs2017} showed that a strict coding advantage in a single undirected network implies that the ratio of the maximum common rate under network coding to that under fractional routing can be arbitrarily large across networks.

Recently, Zhang et al.~\cite{zhang2026} and Braverman and He~\cite{braverman2026} independently disproved the conjecture. Zhang et al.\ used reversible circuits to turn the completion-time advantage established by Haeupler et al.~\cite{haeupler2020} into a throughput advantage. Braverman and He introduced a nondeterministic model of network coding and converted a counterexample in that model into a causal network code.

Undirected multiple-unicast network coding is closely connected to computational complexity. Assuming the multiple-unicast conjecture, earlier work derived lower bounds for the I/O complexity of oblivious matrix transposition~\cite{adler2006} and external-memory integer sorting~\cite{farhadi2019sorting}, and for the size of bounded-degree Boolean circuits for integer multiplication~\cite{afshani2019multiplication}. Conversely, Liu et al.~\cite[Sec.~I]{liu2026sink} observed that OpenAI's results on integer multiplication~\cite{openaiMult} and exact Fourier circuits~\cite{openaiFourier} also imply counterexamples to the conjecture. Li et al.~\cite{li2026sorting} used a coding advantage in undirected multiple-unicast networks to reduce the number of block transfers needed to rearrange data in external memory, yielding a faster external-memory integer sorting algorithm.

How small can a network with a coding advantage be? Zhang et al.~\cite[Sec.~IV-D]{zhang2026} gave a 165-node counterexample, and a 32-node counterexample appears in~\cite[Appendix~C]{swap2026}. Zhang also gave a 15-node counterexample~\cite{zhang2026compact} and a planar counterexample on 25 nodes~\cite{zhang2026planar}. These constructions give upper bounds on the minimum number of coding nodes needed for a coding advantage. We raise the lower bound from seven to nine.

\subsection{From Cut Sufficiency to Metric Packing}
A classical approach to proving the optimality of fractional routing relies on cut sufficiency in multicommodity flow theory. Every network code must satisfy the cut constraints. Whenever these constraints suffice for fractional routing, network coding and fractional routing therefore have the same capacity region. Hu~\cite{hu1963} established cut sufficiency for two sessions and Seymour~\cite{seymour1980} for at most four terminals. For plane graphs, Okamura and Seymour~\cite{okamura1981} and Okamura~\cite{okamura1983} established cut sufficiency for one and two designated faces, respectively. Both endpoints of each session must lie on the boundary of a common designated face, which may vary from session to session.

With five terminals, or with three designated faces in a plane graph, cut constraints can fail to suffice. Does this failure give network coding a throughput advantage? For the four-session instance on the five-node graph $K_{3,2}$ of Okamura and Seymour~\cite{okamura1981}, Jain et al.~\cite{jain2006}, Harvey et al.~\cite{harvey2006}, and Kramer and Savari~\cite{kramer2006edge} independently showed that coding and routing achieve the same maximum common rate. Vamsi and Thakor~\cite{vamsi2026} later characterized the capacity of this network for arbitrary demands.

In earlier work~\cite[Theorems~4 and~5]{liu2026metric}, we extended this observation to broader classes of networks. Using metric packing results from multicommodity flow theory~\cite{karzanov1990,karzanov1994,karzanov2019}, we reduced the comparison of communication costs on the original network to cost comparisons on smaller graphs. A cut corresponds to the metric induced by the two-node complete graph $K_2$. By also allowing metrics induced by $K_{2,3}$, we proved that fractional routing remains optimal for networks with at most five terminals and for plane graphs with at most three designated faces under the same endpoint condition.

Metric packing requires the weighted sum of the graph distances across each edge to be at most the price of that edge. This condition prevents double counting when we add the cost lower bounds on the smaller graphs, but it also restricts which metrics we can combine. Our contraction bound uses information-theoretic relations among the transcripts on different contracted graphs. It allows several contracted graphs to reuse part of the price of an edge and subtracts the session costs counted more than once. The earlier cost bound from metric packing follows as a special case.

\subsection{Information Inequalities in Network Coding}
When cut constraints are insufficient, a central question in multiple unicast is how the encoding and decoding operations themselves can yield tighter lower bounds on communication cost.

Jain et al.~\cite{jain2006} introduced the input--output and crypto inequalities to determine which messages can be recovered from the inputs and outputs of a set of nodes and the communication across the cut. Harvey et al.~\cite{harvey2006} extended this idea to dependencies between arbitrary sets of edges through the notion of informational dominance. Yin et al.~\cite[Theorem~4]{yin2018} later showed that the input--output and crypto rules suffice to characterize informational dominance in connected undirected networks.

These results primarily exploit dependencies among messages and edge transcripts at the end of communication. The order of transmissions also constrains the joint distribution of these random variables.

This principle appears in earlier work on interactive communication. Ahlswede and Csisz{\'a}r~\cite[Lemma~2.2]{ac1993} showed that in a deterministic two-party protocol, conditioning on the transcript cannot increase the mutual information between the parties' initial inputs. Harvey et al.~\cite[Lemma~2.1]{harvey2007chicken} gave an equivalent inequality for two communicating nodes. For public communication among several parties, Csisz{\'a}r and Narayan~\cite[App.~B, (B11)]{csiszar2008channel} used fractional partitions to derive an entropy inequality for the public transcript. In their study of the communication complexity of secure three-party computation with independent inputs, Data et al.~\cite[Lemma~6]{data2016} analyzed one transmission at a time to derive a mutual information inequality relating transcripts on different links.

In public communication, every party observes every transmission. In a multiple-unicast network, a node typically observes only the transmissions it sends or receives. Even when the same amount of information is conveyed, the way it travels among nodes can therefore affect the communication cost.

We use the local transcripts at individual nodes to study the statistical dependence between information transmitted in an interactive protocol and the parties' local observations. Our transcript inequality allows us to select any subset of transmissions and derive an information inequality for the observations at the corresponding nodes. This gives a unified derivation of the input--output, crypto, and informational dominance inequalities in network coding.

\subsection{Network Reductions and the Number of Coding Nodes}
Yin et al.~\cite[Sec.~IV]{yin2018} reduced networks with unit edge prices by contracting complementary edge sets. Their extension to general prices~\cite[Sec.~V]{yin2018} splits each edge price between two copies of the network so that the two shortest-path distances for each session sum to its original distance. Using this reduction and a computer search, they proved that fractional routing is optimal in networks with at most six coding nodes~\cite[Corollaries~2 and~4]{yin2018}. Two other reductions exploit the demands. Session dominance~\cite{liu2026session} reduces the set of demand pairs to check, and session decoupling~\cite{liu2026interaction} reduces the problem to independent subsets of sessions.

In earlier work~\cite[Theorem~7 and its proof]{liu2026metric}, we gave another proof of the six-node result using metric packing. The classification of extreme rays of the six-point metric cone~\cite{grishukhin1992} shows that every semimetric on six points is a nonnegative linear combination of graph metrics induced by five types of graphs with unit edge lengths. It therefore suffices to prove a cost lower bound for each of the five types. All five graphs are bipartite, and in each graph at most one pair of nodes is more than two hops apart. A result of Yin et al.~\cite[Corollary~1]{yin2018} on bipartite graphs and our extension of it~\cite[Lemma~1]{liu2026metric} establish routing optimality on all five graphs.

The classifications of extreme rays of the metric cones on seven and eight points~\cite{grishukhin1992,deza1996,deza2003,deza2018} likewise reduce the edge prices to finitely many cases. Some of the resulting metrics lack the properties used in the six-node proof, so we need cost lower bounds that apply more broadly.

Our contraction bound uses conditional entropies of transcripts to combine cost lower bounds. In the two contracted graphs of Fig.~\ref{fig:twographs}, the prices assigned to a cut edge can sum to more than its original price. Equation~\eqref{eq:twoweighted} subtracts the cost counted twice for sessions with endpoints on opposite sides of the cut. Our transcript inequality also lets us derive cost lower bounds directly from the communication among nodes. Combining these two tools with the classification of extreme rays of the metric cones, we extend the optimality of fractional routing from networks with at most six coding nodes to those with at most eight.

\subsection{Demand Graph Structure and Routing Optimality}
Even with arbitrarily many coding nodes, restrictions on how sessions share endpoints can guarantee the optimality of fractional routing.

In multicommodity flow theory, the structure of the demand graph plays an important role in fractional routing. In particular, when the demand graph consists of two disjoint triangles, the metric packings of Karzanov~\cite{karzanov1989} and Hirai~\cite{hirai2010} use metrics induced by the graph $\Gamma_{3,3}$. Using these results, we previously reduced routing optimality for demand graphs of matching number at most two to a communication cost lower bound on the fixed 16-node network $\Gamma_{3,3}$~\cite[Theorem~8 and its proof]{liu2026metric}.

Cai and Chen~\cite{cai2026} recently proved this bound by bounding the communication in the two directions separately. Together with the reduction, their result establishes that network coding and fractional routing have the same capacity region whenever the demand graph has matching number at most two. We give another proof by applying our transcript inequality directly to the joint entropy of the two directions of communication on each undirected edge. Thus the same information inequality used in the eight-node proof also applies to networks with no restriction on the number of coding nodes.

When the two capacity regions coincide, one can further ask how finely routing must split the flow. Hirai~\cite{hirai2012fractionality} studied fractionality in multicommodity flow problems. Combining these results with the proof by Li and Liu~\cite[Corollary~3.2]{liliu2026multiflows} of Karzanov's half-integrality conjecture~\cite{karzanov1991}, we obtain a quarter-integral routing result. If the demand graph has matching number at most two and edge capacities and demands are nonnegative integers, every demand vector achievable by network coding admits a quarter-integral routing.

\section{Preliminaries}\label{sec:model}
\subsection{Network Model}
Let $G=(V,E)$ be a finite undirected graph representing the communication network. We call $G$ the \emph{supply graph}: its vertices are communication nodes and its edges are physical links. Each edge $e$ has capacity $c_e\ge0$, shared by transmissions in its two directions. There are $k$ independent unicast sessions. Session $i$ requires a source $s_i$ to send a finite-valued message $M_i$ to its destination $t_i\ne s_i$. Sessions may share endpoints, and several sessions may use the same ordered pair of endpoints.

To describe the pattern of communication demands separately from the physical links, form the \emph{demand graph}. Its vertices are the source and destination locations, and its edges are the distinct unordered pairs $\{s_i,t_i\}$. Thus it records which pairs communicate, while their directions, rates, and multiplicities remain part of the session specification. The matching number is the maximum number of edges in the demand graph with pairwise disjoint endpoints.

A coding protocol consists of finitely many transmissions in a prescribed order. Each transmitted symbol is determined by the sender's local source messages and the symbols it has already received. A zero-error protocol lets every destination recover its message for every possible source realization. Transmission timing and control information count toward the communication cost. Independent private randomness can be fixed for zero-error protocols. We specify auxiliary random inputs where they are needed.

We distinguish nodes that can combine information from those that only relay it. Let $C\subseteq V$ contain all source and destination nodes and every other node allowed to encode or decode. We call these the \emph{coding nodes}. At each transmission by a node outside $C$, the protocol specifies in advance which received symbol to forward. Such nodes forward symbols unchanged and without copying them~\cite[proof of Theorem~7]{liu2026metric}. There is no bound on their number. We can treat connected components separately. Sessions between distinct components have zero achievable rate.

\subsection{Achievable Rates}
For a block of length $N$, take independent, uniformly distributed source messages. A zero-error protocol achieves a rate vector $r=(r_1,\ldots,r_k)$ if $H(M_i)\ge Nr_i$ for every session. Entropy is measured in bits. If transmission $t$ uses alphabet $\mathcal Y_t$, it contributes $\log_2|\mathcal Y_t|$ bits to the load of its edge. Let $B_e$ be the sum of these contributions in both directions on $e$. Feasibility requires $B_e\le Nc_e$ for every edge, and the average transmission rate on that edge is $f_e=B_e/N$.

Fractional routing divides each message among paths and forwards the pieces to their destination. Let $\mathcal P_i$ be the set of simple $s_i$--$t_i$ paths, and let $x_{i,P}\ge0$ be the rate assigned to path $P$. A routing achieves $r$ precisely when
\[
\sum_{P\in\mathcal P_i}x_{i,P}=r_i\quad\text{for every }i,
\qquad
\sum_i\sum_{\substack{P\in\mathcal P_i\\e\in P}}x_{i,P}\le c_e
\quad\text{for every }e.
\]
The two conditions ensure that the demands are met and edge capacities are respected.

Write $\mathcal R_{\mathrm{NC}}(G,c;C)$ for the closure of the rate vectors achievable by coding under the restriction to $C$, and $\mathcal R_{\mathrm{FR}}(G,c)$ for the fractional-routing region. The fixed session collection is suppressed in this notation. When $C=V$, we abbreviate the coding region as $\mathcal R_{\mathrm{NC}}(G,c)$. Routing is an allowed coding scheme, so the routing region is contained in the coding region.

\section{Main Results}\label{sec:results}
\subsection{When Fractional Routing Is Optimal}
The first result limits how many nodes may encode or decode. It places no restriction on how the sessions share endpoints.

\begin{theorem}[At most eight coding nodes]\label{thm:main}
For every finite undirected network with $|C|\le8$, arbitrary nonnegative shared edge capacities, and any finite collection of independent unicast demands with endpoints in $C$,
\[
\mathcal R_{\mathrm{NC}}(G,c;C)=\mathcal R_{\mathrm{FR}}(G,c).
\]
The operations at coding nodes need not be linear. The number of forwarding nodes is unrestricted. In particular, taking $C=V$ gives the assertion for every network with at most eight vertices.
\end{theorem}

A coding advantage therefore requires at least nine coding nodes. Section~\ref{sec:finite} proves \hyperlink{pf-main}{Theorem~\ref*{thm:main}} by induction from six coding nodes.

The second result allows every node to code, regardless of network size. It applies when no three sessions have pairwise disjoint endpoints. We give a new proof of the following theorem of Cai and Chen~\cite{cai2026}.

\begin{theorem}[Demand graphs of matching number at most two]\label{thm:matching}
If the demand graph has matching number at most two, then for every undirected supply graph $G$ and every nonnegative capacity vector $c$,
\[
 \mathcal R_{\mathrm{NC}}(G,c)=\mathcal R_{\mathrm{FR}}(G,c).
\]
\end{theorem}

For integer data, the same condition on the demand graph also limits how finely a routing must split the flow.

\begin{corollary}[Quarter-integral routing]\label{cor:quarter}
Suppose the demand graph has matching number at most two and all edge capacities $c_e$ and session demands $r_i$ are nonnegative integers. Then $r\in\mathcal R_{\mathrm{NC}}(G,c)$ if and only if there is a routing of $r$ with $4x_{i,P}$ an integer for every session $i$ and every path $P\in\mathcal P_i$.
\end{corollary}

Section~\ref{sec:gamma} proves \hyperlink{pf-matching}{Theorem~\ref*{thm:matching}} via a cost bound on $\Gamma_{3,3}$ and derives \hyperlink{pf-quarter}{Corollary~\ref*{cor:quarter}} using the integrality results in~\cite{hirai2012fractionality,liliu2026multiflows}.

\subsection{The Transcript Inequality and the Contraction Bound}\label{sec:tools}
\emph{Transcript inequality (Lemma~\ref{lem:records}).} We strengthen entropy subadditivity for the node transcripts of a single protocol. By accounting for transmission order, we show that the sum of the transcript entropies exceeds their joint entropy by at least the total new information conveyed to the receivers.

The same bound holds for local observations and any subset of transmissions, provided each endpoint can recover every selected symbol it sends or receives from its own observation. Only the selected transmissions contribute to the bound. Selecting transmissions within a set of nodes or across a cut gives the input--output and crypto inequalities of Jain et al.~\cite{jain2006}, respectively. Together with the characterization of Yin et al.~\cite[Theorem~4]{yin2018}, these two inequalities imply the informational dominance inequality for connected undirected networks~\cite{harvey2006} (Corollaries~\ref{cor:io}--\ref{cor:dom}).

\emph{Contraction bound (Theorem~\ref{thm:contraction}).} Allowing several nodes to share information at no cost and merging them into one node gives a contracted graph. Our contraction bound combines communication cost lower bounds on several contracted graphs into a lower bound on the original network. The prices assigned to a shared edge can sum to more than its original price because we subtract the session costs counted more than once. For a fixed combination, one minimum cut per session determines the maximum contribution of each bit of that session to the cost lower bound (Proposition~\ref{prop:score}).

Applying the contraction bound to a single cut gives the cut-set bound. If the graph metrics form a fractional metric packing and each satisfies its cost bound, every session attains its full contribution. The contraction bound then recovers our earlier cost lower bound from metric packing~\cite[Theorem~3]{liu2026metric} (Section~\ref{sec:packing}).

\emph{Consequences of both tools.} At unit edge prices, each tool gives a lower bound that counts at least one transmission per bit of every session and at least two when the source and destination are nonadjacent. This implies the partition bound~\cite{qureshi2022}. Each tool also yields the bound of Yin et al.~\cite[Theorem~1]{yin2018} for two edge-disjoint cuts (Lemma~\ref{lem:unit}, Corollary~\ref{cor:cuts}, and Appendix~\ref{sec:knownbounds}).

\section{The Transcript Inequality}\label{sec:rules}

\subsection{The Transcript Inequality and Its Proof}\label{sec:transcript-proof}
We measure the information a transmission conveys to its receiver by the conditional entropy of the symbol given the receiver's prior information. This quantity vanishes if the receiver can already determine the symbol.

Write $Y_{uv}$ for the symbols sent from $u$ to $v$, $T_e$ for the joint transcript in both directions on edge $e$, and $T_v$ for all symbols sent or received by node $v$. For node and edge sets, use $T_A=(T_v)_{v\in A}$ and $T_F=(T_e)_{e\in F}$. A node's \emph{view} consists of its initial input and its transcript so far. All these objects are random variables determined by the protocol inputs. We write $H(X)$, $H(X\mid Y)$, and $I(X;Y\mid Z)$ for entropy, conditional entropy, and conditional mutual information, with logarithms to base two.

\begin{lemma}[Transcript inequality]\label{lem:records}
Let $Z$ be any common conditioning variable and $X_v$ an observation at node $v$. Choose a set $F$ of transmissions. For each
$Y:u\to v$ in $F$, suppose that $(X_u,Z)$ and $(X_v,Z)$ each determine
$Y$. Write $V_Y$ for the receiver's full view just before $Y$. Then
\begin{equation}\label{eq:record}
 \sum_v H(X_v\mid Z)-H((X_v)_v\mid Z)
 \ \ge\ \sum_{Y\in F}H(Y\mid V_Y,Z).
\end{equation}
\end{lemma}

Each term on the right of~\eqref{eq:record} counts only what the receiver did not already know. Following Data et al.~\cite[proof of Lemma~6]{data2016}, we examine the transmissions in order and separate the contributions of the sender and the receiver.

\begin{proof}[\hypertarget{pf-records}{}Proof of Lemma~\ref{lem:records}]
At each node retain only the incident transmissions in $F$, in order.
For fixed $Z$ these are local functions of the observations. The left side is total correlation conditional on $Z$. At each fixed value of $Z$, Watanabe's decomposition~\cite[eq.~(2.34)]{watanabe1960} writes it as a sum of mutual informations between each observation and its predecessors. Local maps cannot increase these terms.
Expand the retained transcripts in time order. For each transmission,
the sender's term is at least its entropy given $Z$ and \emph{all}
earlier transmissions in $F$. These terms cover the joint entropy of
the retained transcripts given $Z$. Equivalently, apply Kumar and Bach~\cite{kumar2013graphical} for each value of $Z$. Take the transmissions in $F$ as vertices and the earlier transmissions in $F$ incident to the sender as parents. Time order makes this graph acyclic. The receiver's term is at least
$H(Y\mid V_Y,Z)$, as its view includes its earlier retained symbols.
Adding proves \eqref{eq:record}.
\end{proof}

With $F$ empty and only two nonconstant observations $X,Y$,
\eqref{eq:record} is $I(X;Y\mid Z)\ge0$. Taking $X=Y$ also gives
$H(X\mid Z)\ge0$.

Take $X_v=T_v$ and select every transmission. Subadditivity gives a nonnegative left side in~\eqref{eq:record}. Lemma~\ref{lem:records} strengthens this statement for the transcripts of a single protocol. The sum of their entropies exceeds their joint entropy by at least the total new information conveyed to the receivers. Appendix~\ref{app:public} compares the local transcripts with a public transcript of the entire network.

\subsection{Information Inequalities Derived from the Transcript Inequality}\label{sec:recovery}
Varying the observations and selected transmissions in Lemma~\ref{lem:records} answers two recovery questions. Which messages can we determine from the initial inputs and incoming symbols of a set of nodes? Which can we recover from the transcript across a cut alone? The answers give the input--output and crypto inequalities of Jain et al.~\cite{jain2006}, respectively. Together with the characterization of Yin et al.~\cite[Theorem~4]{yin2018}, they imply the informational dominance inequality.

Let $S_v$ be the initial input at node $v$ and write $S_U=(S_v)_{v\in U}$. For a set of nodes $U$, write $B_{\rm in}$, $B_{\rm out}$, and $B_{\rm int}$ for the transcripts entering, leaving, and internal to $U$, respectively. Let $D_U$ collect the messages demanded in $U$.

\begin{corollary}[Input--output inequality]\label{cor:io}
For every $U$ and every conditioning variable $Z$,
\begin{equation}\label{eq:group}
 H(S_U,T_U\mid Z)\le \sum_{v\in U}H(S_v\mid Z)
 +\sum_{Y:\bar U\to U}H(Y\mid V_Y,Z).
\end{equation}
In particular, the initial inputs and incoming transcript determine all internal and outgoing transmissions and all messages demanded in $U$:
\begin{equation}\label{eq:inputexact}
 H(B_{\rm int},B_{\rm out},D_U\mid S_U,B_{\rm in})=0.
\end{equation}
\end{corollary}
\begin{proof}
At each node, the initial input and preceding receptions determine every outgoing symbol. Thus the chain rule gives
\[
 H(S_v,T_v\mid Z)=H(S_v\mid Z)+\sum_{Y:\,\cdot\to v}H(Y\mid V_Y,Z).
\]
In Lemma~\ref{lem:records} take $X_v=(S_v,T_v)$ on $U$ and constants elsewhere. Select all internal transmissions. Both endpoints record each selected symbol, so the right side of~\eqref{eq:record} cancels precisely the terms for internal receptions in the sum over $v\in U$. This proves~\eqref{eq:group}. With $Z=(S_U,B_{\rm in})$, its right side vanishes. Decoding now gives~\eqref{eq:inputexact}.
\end{proof}

\begin{corollary}[Crypto inequality]\label{cor:crypto}
Let $P$ be the complete two-way transcript across a cut and $W$ the messages separated by the cut. Then $H(W\mid P)=0$.
\end{corollary}
\begin{proof}
Treat the sides as two parties with independent initial inputs $A$ and $B$. Each can simulate all communication on its side using its input and the preceding cut transcript. Write $P=(Y_1,\ldots,Y_m)$ and let $R_j$ be the input of the party receiving $Y_j$.

Apply Lemma~\ref{lem:records} to this two-party protocol with both observations equal to $P$, no conditioning, and all transmissions selected. The left side is $2H(P)-H(P)$. The receiver's view is equivalent to $(R_j,P_{<j})$, where $P_{<j}$ is the preceding prefix. Hence
\begin{equation}\label{eq:cutchain}
 H(P)\ge\sum_{j=1}^m H(Y_j\mid R_j,P_{<j})
       =H(P\mid A)+H(P\mid B).
\end{equation}
In the two chain rule expansions, the term corresponding to the sender is zero at each step. As $P$ is determined by $(A,B)$, the bound in~\eqref{eq:cutchain} is equivalent to $I(A;B\mid P)\le I(A;B)$, the two-party interaction inequality~\cite{ac1993,harvey2007chicken}. Since $I(A;B)=H(P\mid A,B)=0$,
\[
 0\le I(A;B\mid P)=H(P\mid A)+H(P\mid B)-H(P)\le0.
\]
Thus equality holds in~\eqref{eq:cutchain}. Each party knows the messages it originates and decodes those it demands. Hence $W$ is a function of $(A,P)$ and separately of $(B,P)$. Conditional data processing gives $H(W\mid P)=I(W;W\mid P)\le I(A;B\mid P)=0$.
\end{proof}

For any prefix $P^-$ of the cut transcript, apply the same argument to the protocol stopped at the end of that prefix. The proof of conditional independence uses no decoding assumption, so $I(A;B\mid P^-)=0$. This is the rectangle property of interactive communication~\cite[Lemma~6]{tyagi2015}. In Section~\ref{sec:bound} we use it to control the overlap between costs on contracted graphs.

For a set $K$ of source messages and directed edge transcripts, let $\operatorname{Dom}(K)$ consist of all such variables determined by $K$ in every coding solution on the given network~\cite{harvey2006}. We identify each set with the tuple of its variables.
\begin{corollary}[Informational dominance inequality]\label{cor:dom}
In a connected undirected multiple-unicast network,
\[
 H(\operatorname{Dom}(K)\mid K)=0,\qquad H(\operatorname{Dom}(K))=H(K).
\]
\end{corollary}
\begin{proof}
Start with $K$. Whenever the inputs in a node set and its incoming transcript are known, add the variables in~\eqref{eq:inputexact}. Whenever the entire transcript across a cut is known, add its separated messages by Corollary~\ref{cor:crypto}. These are operations O1 and O2 of Yin et al.~\cite[Sec.~III-A]{yin2018}. Each step adds only functions of $K$. By their Theorem~4, the process stops precisely at $\operatorname{Dom}(K)$. The second equality follows from $K\subseteq\operatorname{Dom}(K)$.
\end{proof}

The multiway submodularity inequality used by Yin et al.~\cite[Theorem~1]{yin2018} also follows from~\eqref{eq:record}. Take $F=\varnothing$, the variables in the intersection of two sets as $Z$, and those in their respective set differences as the two observations. This gives entropy submodularity. Replacing two incomparable sets by their union and intersection cannot increase the sum of their entropies. Each step strictly increases the sum of squared set sizes, so a finite family eventually becomes nested. Multiplicities are preserved, and the $j$th largest set contains exactly the variables occurring at least $j$ times. This gives the desired inequality~\cite[Theorem~2]{harvey2006}.

\subsection{Cost Lower Bounds Derived from the Transcript Inequality}\label{sec:twosteps}
The preceding corollaries identify the messages that a transcript determines. We now use these recovery properties and the transcript inequality to bound the cost of delivering the messages.

On a bipartite graph where both endpoints of each session lie on the same side, Harvey et al.~\cite[Sec.~X-C]{harvey2006} showed that communication in each direction is at least the total demand. On a general undirected graph, each message must leave its source. If the endpoints are nonadjacent, the destination must also receive information from another node. The next lemma shows that we can add these two costs even when a transmission serves several sessions.

\begin{lemma}[Communication cost at unit edge prices]\label{lem:unit}
In an undirected network with unit edge prices, every finite zero-error protocol for independent messages satisfies
\begin{equation}\label{eq:twohops}
 \sum_e H(T_e)\ \ge\ \sum_i H(M_i)
       +\sum_{i:\,s_it_i\notin E} H(M_i).
\end{equation}
\end{lemma}
\begin{proof}
Let $D_v$ collect the messages demanded at $v$ from
nonneighbors. For $Y:u\to v$ denote the previous symbols on that edge
by $E^-$, the previous symbols on the whole network by $P$, and set
$V=V_Y$. Given a fixed global prefix, the initial inputs are independent
across nodes by the rectangle property~\cite[Lemma~8]{tyagi2013}. The sender holds none of $D_v$
initially. Hence $H(Y\mid P,V,D_v)=H(Y\mid P)$. As $E^-$ is part of $V$,
two applications of the two-observation case give
\begin{align}
 &H(Y\mid E^-)-H(Y\mid P)-I(Y;D_v\mid V)\nonumber\\
 &\qquad= I(Y;V\mid E^-)+I(Y;P\mid V,D_v)\ge0.
 \label{eq:hopidentity}
\end{align}
On summing, the first term gives $\sum_e H(T_e)$ and the second the
entropy of the entire transcript, which recovers all messages. The last
term on the left sums to $\sum_v H(D_v)$ by the chain rule at each
receiver. Its initial input is independent of $D_v$, its own transmissions
give it no additional information, and it decodes $D_v$. 
\end{proof}
When each edge costs $a$ and each demand spans exactly two hops, multiplying~\eqref{eq:twohops} by $a$ gives the full shortest-path cost lower bound. We use this case in Section~\ref{sec:remaining}.

For any partition of the nodes into independent sets, two endpoints in the same set are nonadjacent. Equation~\eqref{eq:twohops} therefore counts at least two transmissions per bit for each such session, recovering the bipartite bound of Al-Bashabsheh and Yongacoglu~\cite{bashabsheh2008} for two blocks and, more generally, the partition bound~\cite{qureshi2022}.

Lemma~\ref{lem:unit} counts only two hops for a session spanning three or more. On the union of two edge-disjoint cuts we can count longer distances under the following condition. We derive the bound of Yin et al.~\cite[Theorem~1]{yin2018} in the form of Liu et al.~\cite[Lemma~1]{liu2026metric}, which allows demands in both directions on the same long pair.

\begin{corollary}[Cost bound for two edge-disjoint cuts]\label{cor:cuts}
Let $F=F_1\mathbin{\dot\cup}F_2$ be the union of two edge-disjoint cuts in an undirected graph with unit edge prices. Contract all edges outside $F$ to obtain $Q$, and let $d_Q(s_i,t_i)$ denote the distance between the images of the endpoints of session $i$. If at most one unordered demand pair has distance greater than two in $Q$, then
\begin{equation}\label{eq:yin}
 \sum_{uv\in F}[H(Y_{uv})+H(Y_{vu})]\ge\sum_i d_Q(s_i,t_i)H(M_i).
\end{equation}
Here $Y_{uv}$ is the complete transcript from $u$ to $v$.
\end{corollary}

\emph{Proof idea.} The graph $Q$ is bipartite. If there is a demand pair at distance greater than two, root the graph at one of its endpoints. Otherwise choose any root. Group nodes by distance from the root. For every session between layers, the number of layer cuts crossed equals the distance between its endpoints. We can therefore apply the crypto inequality at each cut. Sessions with distinct endpoints in the same layer cross no layer cut but span two hops. The transcript inequality lets us count their information once at the receivers and once in the joint transcript of the layer cuts. Appendix~\ref{sec:layers} gives the proof.

\section{The Contraction Bound}\label{sec:bound}

Section~\ref{sec:rules} used the transcript inequality to bound communication cost by tracking information as it passes between nodes. For a new network we still have to choose observations and transmissions and decide how to combine the resulting inequalities. Can we instead use cost bounds already proved for smaller networks?

The cut-set bound~\cite[Corollary~25 and Sec.~X-A]{harvey2006} corresponds to contracting each side of a cut to a single node. It counts only sessions separated by the cut, missing messages that must cross the cut and return. The partition bound~\cite{qureshi2022} groups nodes into independent sets. It counts two hops for a session within a set, even when the endpoints are farther apart.

Retaining more nodes in a contraction can account for longer distances. Yin et al.~\cite[Theorem~1]{yin2018} considered two edge-disjoint cuts and contracted all edges outside their union. In the extension by Liu et al.~\cite[Lemma~1]{liu2026metric}, if at most one unordered demand pair in the resulting graph has distance greater than two, each session can be counted at its distance in that graph (Corollary~\ref{cor:cuts}). A contraction can also shorten some distances or even merge the endpoints of a session. Can we preserve those distances in a second graph and combine the two bounds?

Our earlier metric packing method~\cite[Theorem~3]{liu2026metric} combines cost bounds for several graph metrics by taking a weighted sum. On each edge, the weighted sum of the metrics must be at most the edge price. Two graphs that share an edge can violate this condition even when we use them to bound the costs of different sessions.

The contraction bound exploits the information in the transcripts of the contracted graphs. By subtracting the session costs counted twice, we can combine the bounds even when the two prices assigned to a shared edge sum to more than its original price. It imposes no restriction on how the cost bounds on the contracted graphs are proved. We can derive them from the transcript inequality or use existing cost bounds and routing optimality results directly. A result for one class of networks can thus help establish cost bounds for more general topologies.

\subsection{The Main Idea of the Contraction Bound}\label{sec:idea}
If two contracted graphs retain the same edges at full price, adding the two costs counts the transmissions on those edges twice. Yet those edges may carry information about several sessions. Once one graph has accounted for some messages, how much information remains available to the other graph?

Let $T$ be the joint transcript on the shared edges and $M$ a collection of messages. By the definition of mutual information,
\[
 H(T)=I(T;M)+H(T\mid M).
\]
The first term measures how much $T$ reveals about $M$. The second measures the uncertainty left in $T$ once $M$ is known. If deleting the shared edges separates the endpoints of every message in $M$, the boundary of each source component consists of shared edges. Corollary~\ref{cor:crypto} then implies that $T$ determines $M$. Hence
\[
 H(T)-H(T\mid M)=H(M).
\]

When one contracted graph accounts for a set of messages, we retain the conditional entropy given these messages for use in another graph. Replacing $H(T)$ by $H(T\mid M)$ subtracts exactly one copy of $H(M)$ while retaining all the remaining conditional entropy. We first consider two graphs that share a cut.

\subsection{Combining Two Contracted Graphs}\label{sec:twographs}
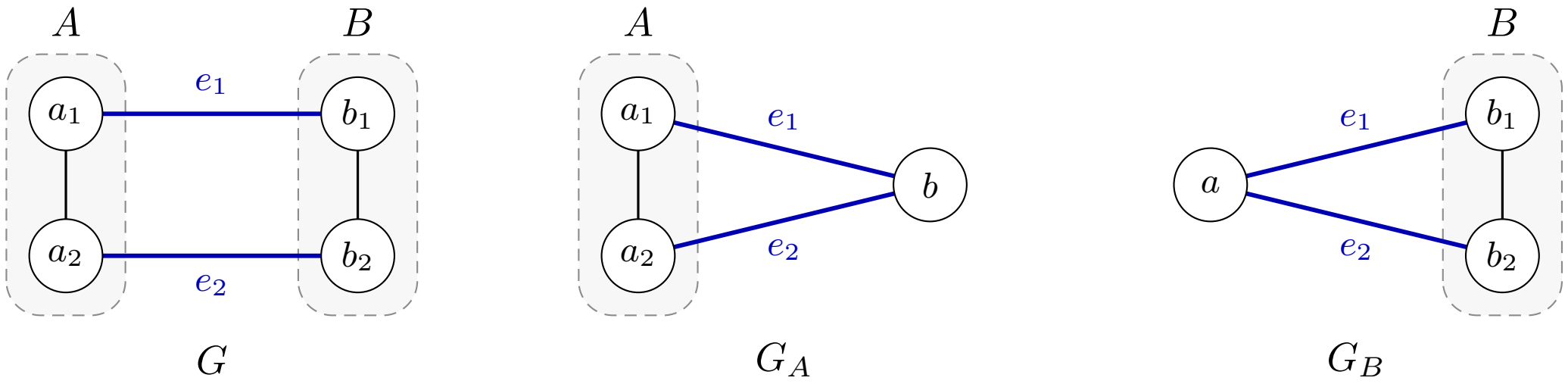
\begin{figure}[!htbp]
\centering
\begin{tikzpicture}[x=1cm,y=1cm,
  pt/.style={circle,draw,fill=white,minimum size=6.4mm,inner sep=1pt,font=\small},
  cutedge/.style={blue!70!black,line width=1.1pt},
  part/.style={rounded corners=3mm,draw=black!45,densely dashed,fill=black!3}]
\foreach \offset/\mode/\name in {0/0/G,5/1/G_A,10/2/G_B}{
  \begin{scope}[xshift=\offset cm]
    \ifnum\mode=2
      \coordinate (a1) at (0,0);
      \coordinate (a2) at (0,0);
    \else
      \draw[part] (-.52,-1.14) rectangle (.52,1.14);
      \coordinate (a1) at (0,.62);
      \coordinate (a2) at (0,-.62);
      \draw[semithick] (a1)--(a2);
      \node at (0,1.42) {$A$};
    \fi
    \ifnum\mode=1
      \coordinate (b1) at (2.55,0);
      \coordinate (b2) at (2.55,0);
    \else
      \draw[part] (2.03,-1.14) rectangle (3.07,1.14);
      \coordinate (b1) at (2.55,.62);
      \coordinate (b2) at (2.55,-.62);
      \draw[semithick] (b1)--(b2);
      \node at (2.55,1.42) {$B$};
    \fi
    \draw[cutedge] (a1)--node[above=1pt,font=\small] {$e_1$} (b1);
    \draw[cutedge] (a2)--node[below=1pt,font=\small] {$e_2$} (b2);
    \ifnum\mode=2
      \node[pt] at (a1) {$a$};
    \else
      \foreach \i in {1,2} \node[pt] at (a\i) {$a_{\i}$};
    \fi
    \ifnum\mode=1
      \node[pt] at (b1) {$b$};
    \else
      \foreach \i in {1,2} \node[pt] at (b\i) {$b_{\i}$};
    \fi
    \node at (1.275,-1.53) {$\name$};
  \end{scope}
}
\end{tikzpicture}
\caption{Graph $G_A$ merges $B$ into $b$, and $G_B$ merges $A$ into $a$. Both graphs retain the blue cut edges $e_1,e_2$. Each black edge survives in only one graph.}
\label{fig:twographs}
\end{figure}

Let $G=(V,E)$ be a connected undirected graph with unit edge prices. Partition its nodes into two nonempty sets $A,B$ and let $\delta A$ be the edges between them. As Fig.~\ref{fig:twographs} shows, we form $G_A$ by keeping the nodes of $A$ distinct and merging $B$ into one node. Reversing the roles gives $G_B$. We discard loops and retain parallel edges. The graphs share exactly the edges of $\delta A$.

On each graph retain only sessions whose endpoints remain distinct and allow every node to code. Choose any linear lower bound on coding cost with nonnegative coefficients that holds for all rates on that graph. Let $L_A$ and $L_B$ be the values of the respective bounds at rates $H(M_i)$. Write $I_{\cross}$ for the indices of sessions with endpoints on opposite sides of the cut.

\begin{proposition}[Cost bound for two contracted graphs]\label{prop:two}
For independent messages and any finite zero-error protocol,
\begin{equation}\label{eq:twographs}
 \sum_{e\in E} H(T_e)\ \ge\ L_A+L_B-\sum_{i\in I_{\cross}}H(M_i).
\end{equation}
\end{proposition}

A session internal to $A$ survives only in $G_A$, and one internal to $B$ survives only in $G_B$. A crossing session survives in both graphs. Subtracting one unit per bit of each crossing session suffices. In particular, if no session crosses the cut, $L_A+L_B$ is a lower bound even though the graphs share the entire cut.

Section~\ref{sec:cutproof} derives~\eqref{eq:twographs} and a weighted version from the general bound. Section~\ref{sec:merge} uses the weighted version to reduce some seven- and eight-node cases to smaller networks.

\subsection{The General Contraction Bound}\label{sec:construct}
We now allow any number of contracted graphs, each with its own partition and prices. To use the conditional entropies of Section~\ref{sec:idea} across several graphs, we specify which messages are given and which transmissions contribute to each entropy.

Let $G=(V,E)$ be connected with at least two nodes and price $\ell_e\ge0$ per bit transmitted on edge $e$. Write $d_\ell(s,t)$ for the minimum total price of a path from $s$ to $t$. Index sessions by $[k]$. We may group independent messages with the same ordered endpoints into one vector, adding their entropies. For a partition $\pi$ of $V$, merge each block into one node to form $G/\pi$, dropping loops and retaining parallel edges. Write $\pi(x)$ for the block of $x$ and $\delta A$ for the edges with exactly one endpoint in $A$.

\emph{Conditional entropy by direction.}
Write $M_K=(M_i)_{i\in K}$. Expand the conditional entropy $H(T_F\mid M_K)$ of the transcript on an edge set $F$ in chronological order. For a direction $d=x\to y$ of an edge $e=e(d)\in F$, let $q_d(F,K)$ collect the terms for transmissions along $d$. With $T_F^-$ denoting the transcript on $F$ before transmission $Y$, the chain rule gives
\begin{equation}\label{eq:pair-record}
 q_d(F,K)=\sum_{Y\text{ sent along }d}H(Y\mid T_F^-,M_K),
 \qquad U(F,K)=\sum_{d:\,e(d)\in F}q_d(F,K)=H(T_F\mid M_K).
\end{equation}
On a single edge, take $F=\{e\}$ and $K=\varnothing$. The two directions sum to $H(T_e)$. Thus the original cost supplies an initial term $q_d(\{e\},\varnothing)$ of weight $\ell_e$ for each direction.

\emph{Combining inequalities.}
We use two operations. Contraction applies a cost bound on a contracted graph. Separation uses the entropy identity for the messages recoverable from a set of edges. Both operations group conditional entropy terms into inputs and outputs and give an inequality of the form
\[
 \text{weighted sum of inputs}-\text{weighted sum of outputs}
 \ \ge\ \text{message cost counted by the operation}.
\]
An output at least as large as an input of another operation can cancel that input when we add the inequalities. Only the remaining inputs need to be covered by the original edges.

Each operation conditions on messages $M_{K_a}$ at an input position $a$ and $M_{K_b}$ at an output position $b$. For a session $i:s\to t$, we abbreviate its indicators as $a=\ind\{i\in K_a\}$ and $b=\ind\{i\in K_b\}$. All terms at one position condition on the same messages. Thus $(d,F)$ at $a$ denotes $q_d(F,K_a)$, and likewise at $b$. We may use any finite number of the following operations, multiplying all weights and contributions of each operation by a common positive factor.

\emph{Contraction.}
Choose a partition $\pi$ and nonnegative prices $c'_e$ on $G/\pi$. For each surviving direction $d=x\to y$, use $(d,\delta\pi(y))$ at $a$ and supply $(d,\delta\pi(x))$ at $b$, both of weight $c'_e$. Choose nonnegative $\alpha_i$ such that $\sum_i\alpha_i r_i$ lower-bounds coding cost on $G/\pi$ at all rates for sessions whose endpoints remain distinct, allowing every node to code. When routing is optimal, the shortest-path distances suffice. For each such session require $a\le b$ and count $\alpha_i(b-a)$ once for the whole graph. Otherwise require $a=b$ and count zero.

\emph{Separation.}
Choose $F\subseteq E$. For both directions of each edge in $F$, use $(d,F)$ at $a$ and supply it at $b$, with unit weight. If deleting $F$ separates $s,t$, count $b-a$ once. Otherwise require $a=b$. The choice $a=1,b=0$ subtracts a contribution counted twice.

\emph{Pairing.}
For direction $d=x\to y$, let $H_x(F)$ be the component of the sender $x$ in $G-F$, including its remaining edges. For each direction pair available outputs, including the initial terms, with required inputs. Weight may be split but used only once. Here $a$ denotes the supplying output and $b$ the receiving input. An output $(d,F)$ at $a$ may supply an input $(d,F')$ at $b$ if
\begin{equation}\label{eq:component-match}
 H_x(F')\subseteq H_x(F)\qquad (d=x\to y)
\end{equation}
as subgraphs. For each positive amount paired, impose
\begin{equation}\label{eq:source-match}
 a\le b\qquad\text{if }s\in V(H_x(F')).
\end{equation}
Thus any message originating in the smaller component and unknown at the input is also unknown at the supplying output. An initial term has no given messages, so its indicator is zero and imposes no restriction. If any input weight is unpaired, require $b=1$ for every source in its component. Discard unused outputs. Pairings describe cancellation, so the operations need no time order.

Fix the operations, weights, and pairings. For each session $i$, an assignment of its binary variables is feasible if it satisfies all the constraints above. Let $\beta_i$ be the sum of its contributions over the operations, each scaled by the corresponding weight. This is the amount counted toward the lower bound per bit of $M_i$.

\begin{theorem}[Contraction bound]\label{thm:contraction}
On the connected undirected graph $G$ above, for independent messages and any finite zero-error protocol, every feasible assignment gives the bound
\begin{equation}\label{eq:contraction}
 \boxed{\displaystyle\sum_{e\in E}\ell_e H(T_e)\ \ge\
       \sum_{i=1}^k \beta_i H(M_i).}
\end{equation}
For every achievable rate vector $r$, we have $\sum_e\ell_e c_e\ge\sum_i\beta_i r_i$.
\end{theorem}

The pairing rules allow the weighted sum of the prices assigned to an edge to exceed its original price. Any feasible assignment with $\beta_i=d_\ell(s_i,t_i)$ for every $i$ gives the full shortest-path cost lower bound.

\subsection{Proof of Theorem~\ref{thm:contraction}}\label{sec:cutproof}
Fix a feasible assignment for each session and use the resulting sets of given messages in~\eqref{eq:pair-record}. Write $r_i=H(M_i)$ and $r(K)=\sum_{i\in K}r_i$. We first consider deterministic protocols. We verify that paired terms cancel and that separation and contraction yield the stated contributions.

\emph{Pairing.}
For $d=x\to y$ set $H_0=H_x(F)$ and $D=\{i:s_i\in V(H_0)\}\setminus K$. Each summand of $q_d(F,K)$ equals
\begin{equation}\label{eq:component-form}
 H\bigl(Y\mid T_{E\setminus E(H_0)}^-,M_{[k]\setminus D}\bigr).
\end{equation}
Indeed, $F$ contains the boundary of $H_0$. Given the boundary prefix, the inside and outside inputs are independent by the argument after Corollary~\ref{cor:crypto}. With this prefix, the inside inputs determine $Y$ and all earlier internal transmissions, including those on edges of $F$. Conditioning further on those internal prefixes and the given inside messages preserves independence from the outside inputs. We can therefore give all remaining outside messages and outside prefixes without changing the entropy.

Thus $q_d$ depends only on $(H_0,D)$, is nondecreasing under inclusion in both coordinates, and vanishes for $D=\varnothing$. Conditions~\eqref{eq:component-match} and~\eqref{eq:source-match} give the two inclusions, so each paired output dominates its input and any unpaired input has value zero.

\emph{Separation.}
If deleting $F$ separates every pair in $J$, the boundary of each source component lies in $F$. Corollary~\ref{cor:crypto} implies that $T_F$ determines $M_J$, so for $J\cap K=\varnothing$,
\begin{equation}\label{eq:pair-recovery}
 U(F,K)-U(F,K\cup J)=r(J).
\end{equation}
Only separated sessions can differ between $K_a$ and $K_b$. Applying this identity to both sets from their intersection gives the signed score $r(K_b)-r(K_a)$.

\emph{Contraction.}
For a priced contraction $\pi,c'$, let $L_\pi(J)$ be the infimum of $\sum_e c'_e c_e^{\prime\prime}$ over capacities $c^{\prime\prime}$ supporting rates $r_i$ for $i\in J$ on $G/\pi$. For any set $J$ of sessions whose endpoints remain distinct and any $K$ disjoint from $J$,
\begin{equation}\label{eq:pair-local}
 \sum_{\substack{d=x\to y\\\pi(x)\ne\pi(y)}}c'_{e(d)}
 [q_d(\delta\pi(y),K)-q_d(\delta\pi(x),K\cup J)]
 \ \ge\ L_\pi(J)\ \ge\ \sum_{i\in J}\alpha_i r_i .
\end{equation}
Fix $M_K$, simulate each block locally, and treat messages outside $J\cup K$ as private inputs at their source blocks. Apply~\eqref{eq:app-upgrade} and average over $M_K$. For a transmission $Y$ from block $B$ to $A$, the prefix on $\delta A$ makes the receiver's inputs independent of the outside inputs determining $Y$ with this prefix, even given $M_K$. The first entropy thus averages to $H(Y\mid T_{\delta A}^-,M_K)$. Given $M_{K\cup J}$ and the prefix on $\delta B$, all other earlier interblock transmissions are determined by the outside inputs and this prefix. By the same independence they give no further information about $Y$. The second entropy therefore averages to $H(Y\mid T_{\delta B}^-,M_{K\cup J})$, proving~\eqref{eq:pair-local}.

Take $K=K_a$ and $J=K_b\setminus K_a$ in each contraction, where $K_a\subseteq K_b$. Summing the weighted input minus output values over all operations gives at least $\sum_i\beta_i r_i$. By pairing, this sum is at most the initial value $\sum_e\ell_e U(\{e\},\varnothing)$, proving~\eqref{eq:contraction}. Independent private inputs can first be fixed and then averaged out, since conditioning reduces entropy. 

For the rate bound, if $\beta_i<0$, set all variables of session $i$ in the operations to one. This assignment is feasible and gives zero without changing any other session's contribution. With nonnegative coefficients, apply $H(T_e)\le Nc_e$ and $H(M_i)\ge Nr_i$, divide by $N$, and take the closure. Restoring any negative coefficients can only decrease the right side.\hfill$\square$

\emph{Derivation of Proposition~\ref{prop:two} and its weighted form.}
Use the notation of Fig.~\ref{fig:twographs}. Allow nonnegative original prices $\ell_e$ and choose $0\le h\le\min_{e\in\delta A}\ell_e$. In $G_A$ price each cut edge at $h$. Keep the original prices on the remaining edges of $G_A$ and on all edges of $G_B$. Evaluate $L_A,L_B$ at these prices. We claim that
\begin{equation}\label{eq:twoweighted}
 \sum_{e\in E}\ell_e H(T_e)\ \ge\ L_A+L_B-h\sum_{i\in I_{\cross}}H(M_i).
\end{equation}
Apply Theorem~\ref{thm:contraction} to the two contractions and one separation of weight $h$ on $\delta A$. Each internal edge supplies the only graph retaining it. For either direction $x\to y$ of a cut edge $e$, let $x\in C$ and $y\in D$, where $\{C,D\}=\{A,B\}$. Use weight $h$ of the original edge for the input of $G_D$. Pair the output of $G_D$ with the separation input and the separation output with the input of $G_C$, both with weight $h$. Graph $G_D$ merges the sending side $C$ and $G_C$ merges the receiving side $D$, so both pairings use the same edge set $\delta A$. Assign the remaining weight $\ell_e-h$ directly to $G_B$. If $h=0$, omit the separation and all zero-weight pairings.

Set both graph inputs to zero and each graph output to one exactly when the endpoints remain distinct there. Set the separation input to one exactly for crossing sessions and its output to zero. Condition~\eqref{eq:source-match} imposes restrictions only for sources in $C$. For these sources the output of $G_D$ and the separation input both indicate whether the destination lies in $D$. The second pairing joins two zeros. The assignment is thus feasible. The contractions contribute $L_A,L_B$ and the separation subtracts $h$ per bit of each crossing session, giving~\eqref{eq:twoweighted}. Taking every $\ell_e=h=1$ proves Proposition~\ref{prop:two}.\hfill$\square$

\subsection{Computing the Contraction Bound by Minimum Cuts}\label{sec:score}
Once the operations, weights, and pairings are fixed, the constraints do not couple different sessions. We can therefore maximize each contribution separately. For session $i$, write each term that can contribute as $w(b-a)$, including the scaling factor in $w$. Each term is at most $w$. Let $W_i$ be the sum of these individual upper bounds. The pairing constraints can prevent us from attaining all of them at once.

\begin{proposition}[Maximum contribution of a session]\label{prop:score}
For fixed operations, weights, and pairings, the largest contribution of session $i$ is
\begin{equation}\label{eq:maxscore}
 \beta_i^{\max}=W_i-\kappa_i,
\end{equation}
where $\kappa_i$ is the minimum $S$--$T$ cut capacity in the directed auxiliary graph constructed below.
\end{proposition}
\begin{proof}
Each term falls short of its maximum by $w(1-b+a)$. To minimize the total shortfall, give each variable position a node in a directed graph with source $S$ and sink $T$. For each term add arcs $S\to b$ and $a\to T$ of capacity $w$. Enforce $a\le b$ by an arc $a\to b$ of capacity $W_i+1$, equality by both directions, and $b=1$ by an arc $S\to b$ of the same large capacity.

Put the ones on the $S$ side. Each pair of score arcs contributes exactly $w(1-b+a)$ to the cut. All ones give a feasible cut of capacity $W_i$, so a minimum cut violates no constraint. Conversely, every feasible assignment gives a cut of capacity $W_i-\beta_i$. A minimum cut thus maximizes $\beta_i$.
\end{proof}

Appendix~\ref{app:auxexample} illustrates the construction and the minimum cut on a four-node path.

\subsection{Known Cost Bounds Derived from the Contraction Bound}\label{sec:packing}
\emph{Cut-set bound.} A single separation on a cut counts each session crossing the cut once, giving the cut-set bound.

\emph{Partition bound.} Apply a separation to the edges incident to each node and another to the entire edge set. Count every session once on the entire edge set and each session with nonadjacent endpoints once more at its destination. This gives Lemma~\ref{lem:unit} and hence the partition bound~\cite{qureshi2022}.

\emph{Two edge-disjoint cuts.} In the graph $Q$ of Corollary~\ref{cor:cuts}, apply a separation at each cut between consecutive layers. Sessions whose endpoints coincide in $Q$ contribute zero. The others contribute their layer difference, or two if both endpoints lie in the same layer. This recovers the bound of Yin et al.~\cite[Theorem~1]{yin2018}. Appendix~\ref{sec:knownbounds} gives the pairings and assignments for these three constructions.

\emph{Metric packing.} In a metric packing, the original edges supply all inputs directly. Fix $\ell$ and a fractional metric packing~\cite[Definition~2]{liu2026metric} with graph metrics $m_j$ and weights $\lambda_j>0$, omitting zero weights. Then
\[
 \sum_j\lambda_j m_j(x,y)\le\ell_e\quad(e=xy\in E),
 \qquad
 \sum_j\lambda_j m_j(s_i,t_i)=d_\ell(s_i,t_i)\quad(i\in[k]).
\]
As in~\cite[Theorem~3]{liu2026metric}, assume that for each $j$ every coding solution on $G$ satisfies
\[
 \sum_{e=xy}m_j(x,y) f_e\ge\sum_i m_j(s_i,t_i)r_i.
\]
For each $j$, put every node in its own block. The contracted graph is $G$ itself, so this inequality allows us to take $\alpha_i=m_j(s_i,t_i)$ at prices $c'_e=m_j(x,y)$. Scale this contraction by $\lambda_j$.

For each direction $x\to y$ of $e$, the first packing condition lets us assign $\lambda_j m_j(x,y)$ of the initial weight $\ell_e$ to each input $j$. Since $e\in\delta\{y\}$, we have $H_x(\delta\{y\})\subseteq H_x(\{e\})$, verifying~\eqref{eq:component-match}. Discard all outputs. Setting $a=0,b=1$ throughout attains every score in full. Thus $\kappa_i=0$ and $W_i=d_\ell(s_i,t_i)$ by the second packing condition. Taking $c_e=f_e$ in Theorem~\ref{thm:contraction} gives $\sum_e\ell_e f_e\ge\sum_i d_\ell(s_i,t_i)r_i$. If such packings exist for all $\ell\ge0$, routing duality gives equality of the capacity regions.

For $m_j(x,y)=d_{Q_j}(\phi_j(x),\phi_j(y))$, suppose the shortest-path cost bound holds on the unit-length graph $Q_j$ for the mapped sessions. We may then merge nodes with the same image. Forwarding each surviving edge's transmissions along a shortest path in $Q_j$ costs $m_j(x,y)$ per bit, justifying the same coefficients~\cite[Lemma~2]{liu2026metric}. The pairing still works since every edge entering a block $B$ lies in $\delta B$. Sessions with merged endpoints have coefficient zero and take $a=b=0$.

\section{Routing Optimality with at Most Eight Coding Nodes}\label{sec:finite}
Yin et al.~\cite[Corollary~2]{yin2018} proved that coding and fractional routing have the same capacity region on every network with at most six nodes. Their Corollary~4 allows any number of additional forwarding nodes. Our earlier work~\cite[Theorem~7]{liu2026metric} gives a proof by metric packing that avoids computer search. To extend the equality to seven and then eight nodes, we either merge two nodes using the contraction bound or apply the transcript inequality on the given network.

\subsection{From Arbitrary Networks to Finitely Many Metric Representatives}\label{sec:reduce}

At nonnegative prices $\ell$ and without capacity constraints, sending each session along a cheapest path gives the minimum routing cost $\sum_i r_i d_\ell(s_i,t_i)$. By multicommodity flow duality~\cite{iri1971,onaga1971,leighton1999}, fractional routing achieves $r$ under capacities $c$ if and only if $\sum_e\ell_e c_e\ge\sum_i r_i d_\ell(s_i,t_i)$ for every choice of nonnegative prices. To prove Theorem~\ref{thm:main}, it thus suffices to establish these inequalities for every rate vector achievable by coding~\cite{lili,yin2018,liu2026metric}.

Fix a length-$N$ coding protocol and edge prices $\ell$. Work in one connected component at a time. Each symbol sent by a coding node follows a prescribed chain of forwarding steps. Discard chains that end at a relay and retain locally any symbol returning to its sender. For each remaining chain from $u$ to $v$, deliver the symbol directly on the complete graph on $C$ at price $d(u,v)=d_\ell(u,v)$~\cite[discussion preceding Corollary~4]{yin2018}. Preserving the alphabets and the order of arrivals preserves every decoding outcome.

Let $B'_{uv}$ be the total load in both directions on $uv$ in this complete graph and $T_{uv}^{\old}$ its joint transcript before normalization. Each symbol incurs its alphabet charge once per physical hop, and $d(u,v)$ is at most the price of the path it followed. Hence
\[
 \sum_{\{u,v\}\in\binom C2} d(u,v)H(T_{uv}^{\old})
 \le \sum_{\{u,v\}\in\binom C2} d(u,v)B'_{uv}
 \le \sum_{e\in E}\ell_e B_e
 \le N\sum_{e\in E}\ell_e c_e .
\]
It thus suffices to prove, on the complete graph on $C$ with prices $d$, that every zero-error protocol for independent finite-valued messages satisfies
\begin{equation}\label{eq:costtarget}
 \sum_{\{u,v\}\in\binom C2}d(u,v)H(T_{uv}^{\old})
 \ge \sum_i d(s_i,t_i)H(M_i).
\end{equation}
Indeed, $H(M_i)\ge Nr_i$ and $d(s_i,t_i)=d_\ell(s_i,t_i)$. Dividing by $N$ gives the required routing inequality, which also holds in the closure by continuity.

A \emph{semimetric} on $V$ is a symmetric, nonnegative function $d$ with $d(u,u)=0$ and $d(u,v)\le d(u,w)+d(w,v)$ for all vertices. It is a \emph{metric} if distinct vertices have positive distance. Nonnegative edge prices give a shortest-path semimetric, possibly with zero distances between distinct nodes.

Even with a fixed number of nodes, infinitely many price assignments remain. The \emph{metric cone} $\MET_n$ consists of all semimetrics on $n$ labeled vertices. Since it is defined by finitely many homogeneous linear inequalities, every semimetric can be written as
\[
d=\sum_q\alpha_q d^{(q)},\qquad \alpha_q\ge0,
\]
where each $d^{(q)}$ generates an extreme ray. A nonzero semimetric generates an \emph{extreme ray} when it cannot be split into two nonproportional semimetrics. These rays supply the basic cases. Their cost inequalities apply to the same protocol with the respective edge prices $d^{(q)}$; adding them with weights $\alpha_q$ gives the inequality at prices $d$. We used this extreme-ray decomposition of the metric cone to construct the metric packing for our six-node proof~\cite[Theorems~3 and~7]{liu2026metric}.

Two final identifications make the list smaller. First, if $d(u,v)=0$, the triangle inequalities imply that $u$ and $v$ have equal distances to every other vertex. Merging each zero-distance class gives a metric on fewer vertices; the zero semimetric itself satisfies the cost inequality immediately. Second, relabeling the vertices does not change a cost inequality. Extreme rays related by relabeling form a permutation \emph{orbit}, so one representative per orbit suffices.

The metric cones $\MET_7$ and $\MET_8$ have 55,226 and 119,269,588 extreme rays, respectively. Up to permutation, these give 46 and 3,918 representatives~\cite[Table~1]{deza2018}. The two totals follow from the enumerations in~\cite[Corollary~2]{deza1996} and~\cite[Proposition~1]{deza2003}, respectively.

\subsection{Reduction to Fewer Nodes}\label{sec:merge}
It remains to prove the cost bound for finitely many representatives on seven and eight nodes. Routing is already optimal on at most six nodes. We would like to use this result for seven nodes and then use the seven-node result for eight. For which representatives can we reduce the number of nodes by merging a pair?

Suppose that in a semimetric $d$ on $n$ nodes, two nodes $u,v$ have the same distance to every other node, so that
\begin{equation}\label{eq:equaloutside}
 d(u,x)=d(v,x)\qquad\text{for every }x\notin\{u,v\}.
\end{equation}
Merging $u$ and $v$ preserves all distances except possibly $d(u,v)$. The smaller network therefore gives the desired bound for all sessions except those between $u$ and $v$. How can we recover the cost of these sessions?

Keep $u$ and $v$ separate and merge all other nodes into one. With suitable prices, this second graph has just three nodes and preserves $d(u,v)$. Both graphs retain the edges joining $\{u,v\}$ to the other nodes. We combine their bounds by a single separation on this cut, canceling exactly the extra cost counted for sessions that cross it.

\begin{lemma}[Merging two nodes at equal distances from all other nodes]\label{lem:merge}
Let $n\ge4$. If routing is optimal for all networks on at most $n-1$
nodes, then \eqref{eq:costtarget} holds on the complete graph priced
by any $d$ satisfying \eqref{eq:equaloutside}.
\end{lemma}
\begin{proof}
Let $A=\{u,v\}$, $B=V\setminus A$, and $h=\min_{x\in B}d(u,x)$.
Form $G_A$ by merging $B$ and $G_B$ by merging $A$.
In $G_A$ give the edges to the merged node price $h$ and retain the
price $d(u,v)$ on $uv$. The triangle inequality gives $d(u,v)\le2h$,
so this three-node graph preserves the distance between $u$ and $v$.
In $G_B$ keep the original prices. By \eqref{eq:equaloutside} this
graph realizes the distances on $V\setminus\{v\}$ with $u$ representing
the pair. Each graph has at most $n-1$ nodes, so by hypothesis we
may use its shortest-path distances as coefficients.

Let $L_A,L_B$ be the minimum routing costs on the two graphs at rates $H(M_i)$, and let $I_{\cross}$ index the crossing sessions. By~\eqref{eq:equaloutside}, $h$ is the minimum price on the cut. Applying~\eqref{eq:twoweighted} to these graphs gives
\[
 \sum_{xy\in E} d(x,y)H(T_{xy})\ge L_A+L_B-h\sum_{i\in I_{\cross}}H(M_i).
\]
Each internal session retains its distance in just one graph. Each
crossing session retains its distance in $G_B$ and contributes $h$
per bit in $G_A$, exactly canceled by the separation. This proves
\eqref{eq:costtarget}, including the case $d(u,v)=0$.
\end{proof}

\begin{figure}[!htbp]
\centering
\begin{tikzpicture}[
  vertex/.style={circle,draw=black,fill=white,inner sep=0pt,minimum size=6.4mm,font=\small},
  shared/.style={draw=blue!65!black,line width=1pt},
  fixed/.style={draw=black,line width=.65pt}]
\begin{scope}
  \coordinate (s1) at (-2,1.5);  \coordinate (s2) at (2,1.5);
  \coordinate (v) at (-2,-1.5);  \coordinate (t3) at (2,-1.5);
  \coordinate (s3) at (-1,.65);  \coordinate (t1) at (1,.34);
  \coordinate (t2) at (-.27,-.72);
  \draw[fixed] (s2)--(s1)--(v)--(t2)--(t1);
  \foreach \w in {s3,t3}
    \foreach \u in {s2,t1,v} \draw[shared] (\w)--(\u);
  \foreach \n/\lab in {s1/s_1,s2/s_2,s3/s_3,t1/t_1,t2/t_2,t3/t_3,v/v}
    \node[vertex] at (\n) {$\lab$};
  \node at (0,-2.3) {(a) $G$};
\end{scope}
\begin{scope}[xshift=5.55cm]
  \coordinate (u1) at (-2,1.5);  \coordinate (u2) at (2,1.5);
  \coordinate (r) at (-2,-1.5);  \coordinate (z1) at (2,-1.5);
  \coordinate (z2) at (0,-1.5);  \coordinate (a) at (.28,.09);
  \draw[fixed] (u2)--(u1)--(r)--(z2)--(z1);
  \foreach \u in {u2,z1,r} \draw[shared] (a) to[bend left=14] (\u) to[bend left=14] (a);
  \foreach \n/\lab in {u1/s_1,u2/s_2,z1/t_1,z2/t_2,r/v,a/a}
    \node[vertex] at (\n) {$\lab$};
  \node at (0,-2.3) {(b) $G_B$};
\end{scope}
\begin{scope}[xshift=11.1cm]
  \coordinate (u3) at (-2,0); \coordinate (b) at (0,0); \coordinate (z3) at (2,0);
  \foreach \u in {u3,z3} {
    \draw[shared] (b)--(\u);
    \draw[shared] (b) to[bend left=40] (\u) to[bend left=40] (b);
  }
  \foreach \n/\lab in {u3/s_3,z3/t_3,b/b} \node[vertex] at (\n) {$\lab$};
  \node at (0,-2.3) {(c) $G_A$};
\end{scope}
\end{tikzpicture}
\caption{(a) The seven-node network of Yin et al.~\cite[Fig.~6]{yin2018}. (b) $G_B$ merges $s_3$ and $t_3$. (c) $G_A$ merges the other five nodes. Both contracted graphs retain all six blue edges at unit price.}
\label{fig:yinseven}
\end{figure}
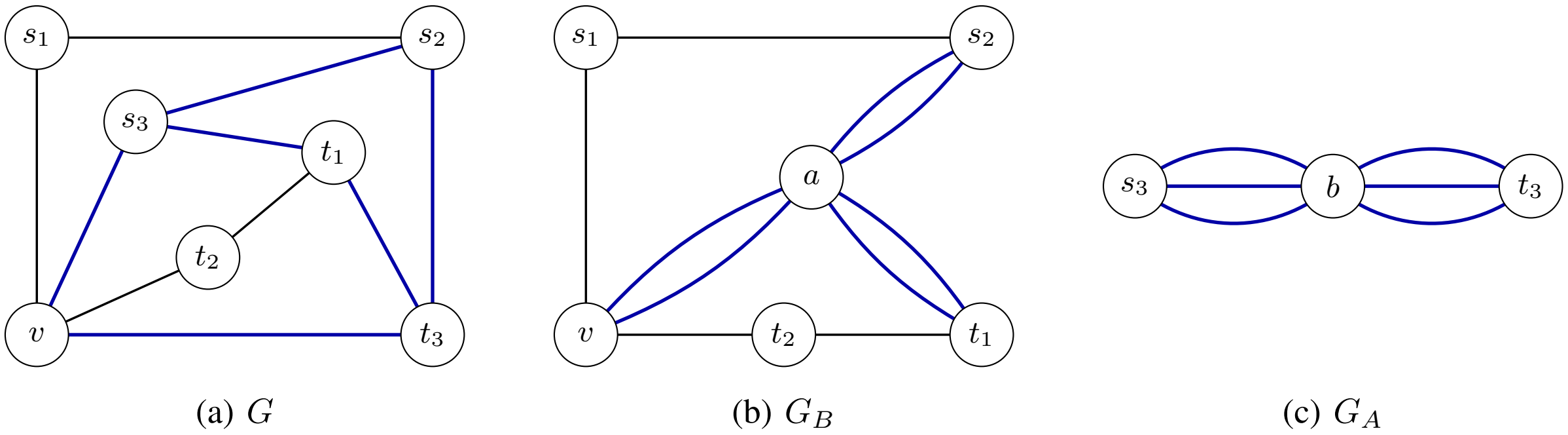

Among networks with unit edge prices, at most seven nodes and at most three sessions, the only case left open by Yin et al.~\cite[Corollary~3]{yin2018} was the network in Fig.~\ref{fig:yinseven}(a). Nodes $s_3$ and $t_3$ have the same neighbors and hence equal distances to every other node. Merging these two nodes preserves the three-hop distances of the first two sessions. Merging the other five nodes preserves the two-hop distance of the third session. Both graphs have at most six nodes, so fractional routing is optimal on each~\cite[Corollary~2]{yin2018}. As in the proof of Lemma~\ref{lem:merge}, we apply~\eqref{eq:twoweighted}. No session crosses the cut between $\{s_3,t_3\}$ and the other five nodes, so the correction term vanishes. Sending one bit per session therefore costs at least $3+3+2=8$. Shortest-path routing attains this bound.

\subsection{The Transcript Inequality for the Remaining Cases}\label{sec:remaining}

If no two nodes satisfy~\eqref{eq:equaloutside}, we prove the cost bound on the original node set. Every distance between distinct nodes is now positive, since two nodes at distance zero would be equidistant from every other node.

Fix a metric $d$ on $n$ labeled vertices. Start with an edge of price $d(u,v)$ between every pair. If $d(u,v)=d(u,w)+d(w,v)$, a transmission on $uv$ can instead be relayed through $w$ at no greater cost. Repeating this replacement removes redundant links while preserving every shortest-path distance.

There is a corresponding simplification of demands. If the endpoints of a session lie along a shortest path between a more distant pair, extend the session to that pair by forwarding its message along the additional portions of the path. The routing cost increases by the added path length times the message entropy, while the coding cost increases by at most that amount. Hence a cost lower bound for the extended session implies the one for the original session. This is the session-dominance argument of Liu et al.~\cite[Definitions~1--2 and Theorem~1]{liu2026session}. The argument above also applies to real prices and charges each extension by message entropy.

Write $E_d$ for the retained edges and $D_d$ for the pairs that admit no further extension, called maximal geodesic demand pairs. It suffices to consider communication on $E_d$ and demands in both directions on the pairs in $D_d$. Appendix~\ref{app:pairs} gives the precise criteria and justifies the two reductions.

Suppose every retained edge has price $a$ and every maximal pair has distance $2a$. The source and destination of each message are then nonadjacent. Equation~\eqref{eq:twohops} counts at least two transmissions per bit, so multiplication by $a$ gives the shortest-path cost bound.

For the other metrics, we need to account for the actual distance of each demand pair. In Lemma~\ref{lem:records}, we can select all transmissions on a subset of edges or use the empty selection to obtain nonnegativity of conditional mutual information. Corollaries~\ref{cor:io} and~\ref{cor:crypto} identify messages recoverable from known transcripts. We then take a nonnegative weighted sum of the resulting inequalities so that each edge has its price as coefficient and each demand has its distance as coefficient. Appendix~\ref{sec:weighted-transcripts} explains how to construct and verify these sums.

\subsection{Induction from Six to Eight Nodes}\label{sec:induction}

\begin{proof}[\hypertarget{pf-main}{}Proof of Theorem~\ref{thm:main}]
First consider seven nodes. For a pair satisfying~\eqref{eq:equaloutside}, Lemma~\ref{lem:merge} reduces the claim to routing optimality on networks with at most six nodes, established by Yin et al.~\cite[Corollary~2]{yin2018}. The two arguments in Section~\ref{sec:remaining} give the cost bound for the other representatives. The extreme-ray decomposition gives~\eqref{eq:costtarget} for every semimetric on seven coding nodes. The load comparison and routing duality in Section~\ref{sec:reduce} then establish routing optimality for seven coding nodes.

This seven-node result lets us apply Lemma~\ref{lem:merge} on eight nodes. Section~\ref{sec:remaining} again treats the remaining representatives directly, without relying on any other eight-node case. Table~\ref{tab:coverage} in Appendix~\ref{app:coverage} reports the verification of all 46 seven-node and 3,918 eight-node representatives.

Applying the same decomposition on eight coding nodes proves~\eqref{eq:costtarget} for every eight-point semimetric. The same load comparison and routing duality give equality of the two capacity regions with any number of additional forwarding nodes.
\end{proof}

\section{Routing Optimality for Demand Graphs of Matching Number at Most Two}\label{sec:gamma}

\subsection{Reduction to \texorpdfstring{$\Gamma_{3,3}$}{Γ(3,3)}}\label{sec:gamma-reduce}

We now allow any number of coding nodes and assume that no three sessions have pairwise disjoint endpoints. By our earlier reduction~\cite[Theorem~8 and its proof]{liu2026metric}, it suffices to prove the shortest-path cost bound on the graph $\Gamma_{3,3}$ with unit edge prices. This graph arises in the metric packing for the demand graph $K_3+K_3$~\cite{karzanov1989,hirai2010}. Let
\[
A=\{a_0,a_1,a_2\},\quad B=\{b_0,b_1,b_2\},\quad
X=\{x_{ij}:0\le i,j\le2\}.
\]
The graph $\Gamma_{3,3}$ has vertices $A\cup B\cup\{o\}\cup X$. Each $x_{ij}$ is adjacent to $a_i,b_j,o$; these are its 27 unit-price edges. Its six maximal geodesic demand pairs are $\binom A2\cup\binom B2$, all at distance four.

\subsection{A Communication Cost Lower Bound on \texorpdfstring{$\Gamma_{3,3}$}{Γ(3,3)}}\label{sec:gamma-cost}

\begin{theorem}[$\Gamma_{3,3}$ cost bound]\label{thm:gamma}
For every independent demand collection on $\Gamma_{3,3}$,
\[
\sum_e H(T_e^{\old})\ge\sum_i d_{\Gamma_{3,3}}(s_i,t_i)H(M_i).
\]
\end{theorem}
\begin{proof}
By Cai and Chen~\cite[Supplementary Lemma~S16]{cai2026}, every ordered pair of distinct vertices lies, in order, on a shortest path between two vertices of $A$ or two vertices of $B$. Session dominance~\cite{liu2026session}, as in Section~\ref{sec:remaining}, reduces the proof to demands in both directions on the six maximal pairs. All six distances are four, so it suffices to lower-bound communication cost by four times the total source entropy.

Permuting $A$ and $B$ independently and allowing the two sets to be exchanged maps any directed maximal demand to any other. After averaging over these symmetries, it suffices to distinguish communication between the terminals and $X$ from communication between the center and $X$. Averaging preserves the total cost and total source entropy, so the original rates may be arbitrary.

We apply the input--output inequality derived from the transcript inequality to five node sets. Conditioning on boundary transcripts and known messages leaves the remaining messages in distinct components independent. Using this property, we combine the five inequalities with basic entropy inequalities. Appendix~\ref{app:gamma-check} gives the calculation. With total source entropy normalized to six, the resulting cost lower bound is 24, as required. The zero-entropy case is immediate.
\end{proof}

For sessions on the six maximal pairs, Cai and Chen~\cite[Theorem~2]{cai2026} group the directed edges into two opposite orientations and show that the sum of transcript entropies in each orientation is at least twice the total source entropy. Their Theorem~3 bounds the sum of directed transcript entropies for arbitrary sessions. Here we bound the total cost directly using the joint transcript on each undirected edge.

\subsection{Routing Optimality and Quarter-Integral Routing}\label{sec:gamma-routing}

\begin{proof}[\hypertarget{pf-matching}{}Proof of Theorem~\ref{thm:matching}]
Theorem~\ref{thm:gamma} gives the unit-price cost bound for every collection of sessions on $\Gamma_{3,3}$. By the reduction in~\cite[Theorem~8 and its proof]{liu2026metric}, this implies $\mathcal R_{\mathrm{NC}}(G,c)\subseteq\mathcal R_{\mathrm{FR}}(G,c)$ whenever the demand graph has matching number at most two. The reverse inclusion holds because coding permits routing.
\end{proof}

\begin{proof}[\hypertarget{pf-quarter}{}Proof of Corollary~\ref{cor:quarter}]
By Theorem~\ref{thm:matching}, $r\in\mathcal R_{\mathrm{NC}}(G,c)$ implies that $r$ admits a fractional routing. Sum the demands of all sessions with the same unordered pair of endpoints. The resulting integer demands remain fractionally feasible because the two directions share edge capacity.

For $K_3+K_3$, Li and Liu~\cite[Corollary~3.2]{liliu2026multiflows} give a quarter-integral routing. For every other demand graph of matching number at most two, the classical integrality results~\cite{rothschild1966,seymour1980,lomonosov1985,karzanov1987} summarized in~\cite[Sec.~1, Theorems~1.1 and~1.2]{hirai2012fractionality} give a half-integral routing. Indeed, doubling all capacities and demands makes their incident sum even at every node. An integral routing of the doubled instance then gives a half-integral routing of the original instance upon division by two.

In either case, split the flow for each pair into units of $1/4$. Assign $4r_i$ units to each session $i$ on that pair and orient their paths from $s_i$ to $t_i$. This preserves the total flow on every edge. Conversely, with block length four, sending $4x_{i,P}$ bits of message $i$ along each path $P$ respects every edge capacity and delivers $4r_i$ bits to each destination $t_i$.
\end{proof}

\section{Conclusion}
We studied when network coding and fractional routing have the same capacity region in undirected multiple-unicast networks. To this end, we introduced two general tools for deriving lower bounds on communication cost. The transcript inequality uses the order of transmissions in interactive communication to strengthen entropy subadditivity for the node transcripts of a single protocol. The contraction bound relates cost lower bounds on networks of different sizes by merging nodes. Drawing on the communication process and the network topology, respectively, these two tools unify and extend several existing lower bounds on communication cost.

Combining the two tools, we proved that network coding and fractional routing have the same capacity region in undirected networks with at most eight coding nodes and arbitrarily many forwarding nodes. We also used the transcript inequality to give a new proof that fractional routing is optimal whenever the demand graph has matching number at most two. Under the same condition on the demand graph, we further proved that if edge capacities and session demands are nonnegative integers, quarter-integral routing suffices to meet any demands achievable by network coding.

Counterexamples to the multiple-unicast conjecture show that network coding can offer a throughput advantage in undirected networks. Our results clarify how the size of the network and the structure of the demands constrain when such an advantage is possible. Together with the known counterexamples~\cite{zhang2026compact,zhang2026planar}, our results place the minimum number of coding nodes needed for a coding advantage between 9 and 15 in general undirected networks and between 9 and 25 in planar undirected networks, inclusive. Determining these two minima and characterizing more generally when network coding offers a throughput advantage remain open problems.

\section*{Acknowledgement}
\addcontentsline{toc}{section}{Acknowledgement}
The authors used OpenAI's ChatGPT and Codex to assist with exploring proof strategies, developing and examining mathematical arguments, implementing and debugging programs for computer-assisted proofs, formalizing proofs in Lean~4, reviewing the relevant literature, and drafting and revising the manuscript. The authors take full responsibility for the correctness, originality, and integrity of all content, including the mathematical proofs, computer programs, and references.

\appendices
\section{Auxiliary protocol lemmas}
\label{app:protocol-lemmas}

We first prove the normalization used in Appendix~\ref{sec:weighted-transcripts} and the simulation used in Theorem~\ref{thm:contraction}. We then give two applications of the transcript inequality and justify the reductions of edges and demands in Section~\ref{sec:remaining}. All protocols have a fixed finite transmission schedule.
An edge transcript contains both transmission directions in their prescribed
order. Initially independent messages are denoted by $M=(M_i)_i$, and all
nonlocal messages must be decoded at their destinations. Independently
generated local auxiliary inputs are included only when explicitly stated.
Entropy-rate limits below are taken along one common subsequence, so that
every displayed entropy inequality refers to the same limiting family.

\subsection{Sequential compression and normalized transcripts}
\label{app:normalization}

We compress each transmission to the conditional-entropy rate needed by its receiver, obtaining the normalization identities for the cost certificates. Start with a deterministic zero-error protocol. Let $S_v$ be the original messages held at vertex $v$, and $T_v^-$ its transcript before the current transmission. In the entropy expressions of this appendix, $E$ denotes the complete network transcript. At event $t$, let $Y_t$ be
the transmitted symbol and $V_t$ the receiver's full view immediately before
reception. Put $\beta_t=H(Y_t\mid V_t)$,
$L=\sum_t\beta_t$, and $R=H(M)$. The local chain rule gives
\begin{equation}
 L=\sum_v H(T_v\mid S_v)=\sum_v H(T_v)-R.
 \label{eq:app-local-chain}
\end{equation}
The second equality uses cut-transcript recovery of the nonlocal messages
originating at $v$. The receiver knows all earlier symbols on the same edge;
consequently, for every $e$,
\begin{equation}
 \sum_{t:e(t)=e}\beta_t
 \le \sum_{t:e(t)=e}H(Y_t\mid\text{earlier symbols on }e)
 =H(T_e).
 \label{eq:app-edge-chain}
\end{equation}

Tyagi et al.~\cite[Sec.~VI]{tyagi2017} simulate two-party protocols round by round using interactive compression. Here the schedule is fixed and each event needs only a one-way code. Run $N$ independent copies of the original protocol. At each original event,
compress $Y_t^N$ using Slepian--Wolf coding with the receiver's known $V_t^N$ as decoder side information, at a rate approaching $H(Y_t\mid V_t)$ per copy~\cite[Theorem~2 and Section~IV]{slepian1973}. The encoder only needs $Y_t^N$: it sends the bin index of the input sequence, and the receiver uses $V_t^N$ to recover that sequence. Fix the binning codes and simulate the transmissions in their original order. Before the first error, the simulated and ideal
histories agree; the probability of a first error at event $t$ is bounded by
the corresponding ideal decoding error. A union bound over the fixed
finite event schedule proves vanishing total simulation error.

Writing $Q_{uv}^{(N)}$ for the fixed number of transmitted bits in direction $u\to v$,
the construction gives
\begin{equation}
 \frac{Q_{uv}^{(N)}+Q_{vu}^{(N)}}{N}
 \le \sum_{t:e(t)=uv}\beta_t+o(1)
 \le H(T_{uv})+o(1).
 \label{eq:app-compression-budget}
\end{equation}
Given the local source, the new and old node transcripts determine each
other up to vanishing error. Let $S_{-v}$ denote the original messages at all other nodes. The cut rectangle property for the new protocol gives
\begin{equation}
 H(S_v^N\mid T'_v)
 =H(S_v^N\mid T'_v,S_{-v}^N)=o(N).
\end{equation}
The last bound follows because the other side can decode the messages
originating at $v$, up to the simulation error. All relevant logarithmic
alphabet sizes are $O(N)$; Fano's inequality therefore converts the reconstruction error probabilities into conditional-entropy losses. The required joint entropies of node
transcripts and original messages, divided by $N$, are preserved.

Let $L'_N$ be the sum of conditional entropies at all receptions in the new protocol. Then
$L'_N/N\to L$, while
\begin{equation}
 L'_N\le\sum_e H(T'_e)
 \le\sum_{uv\text{ directed}}H(Y'_{uv})
 \le\sum_{uv\text{ directed}}Q_{uv}^{(N)}=NL+o(N).
\end{equation}
The finite family of normalized entropy coordinates is bounded, so choose
one convergent subsequence and set
$b_{uv}=\lim_N H(Y'_{uv})/N$. Every nonnegative gap in this display has
vanishing normalized sum, hence each individual edge gap vanishes. Thus
\begin{align}
 \sum_{uv\text{ directed}}b_{uv}&=\sum_vh(T_v)-R,\\
 h(T_{uv})&=b_{uv}+b_{vu},\\
 b_{uv}+b_{vu}&\le H(T_{uv}^{\mathrm{old}}).
 \label{eq:app-normalization-final}
\end{align}
The normalized sum of reception conditional entropies on each edge has the same limit $h(T_e)$. Joint entropies of edge subsets are also evaluated in the new protocol. Multiplying each final edge inequality by its nonnegative price and adding compares the new protocol cost with the original one.

In fact the gap between the sum of reception conditional entropies
and the transmission budget vanishes separately for every direction,
since every gap is nonnegative. Applying the first equality
of~\eqref{eq:app-local-chain} at each node, and using the recovery of
$S_v^N$ from $T'_v$ up to $o(N)$ bits, gives~\eqref{eq:normnode}.
The same estimates apply to a selected collection of whole edges in
\eqref{eq:record}. If recovery at an endpoint has conditional entropy
$o(N)$, adjoining the recovered transcript there changes the normalized
sum by $o(1)$. This justifies using the exact recovery relations in
the limiting coordinates.

\subsection{Communication cost after contraction}
\label{app:innovation-upgrade}

Fix a partition $\pi$ of the nodes. On $G/\pi$, each node simulates
its entire block, performing all transmissions within the block locally.
Retain any set $J$ of sessions whose endpoints lie in distinct blocks.
For any $K$ disjoint from $J$, fix $M_K$ at a value of positive probability.
Treat every message outside $J\cup K$ as a private input at its source
block, even if its destination lies in another block. The retained
messages and the private inputs remain independent.

Compute entropies below under this conditional law. For a transmission
$Y$ between blocks, let $P_Y$ be the transcript of all earlier
transmissions between blocks and $V_Y$ the receiver's full view,
including its private inputs. Set $b_Y=H(Y\mid V_Y)$ and
$r_Y=H(Y\mid M_J,P_Y)$. At nonnegative edge prices $c'_e$ and rates
$r_i=H(M_i)$ for $i\in J$, the cost infimum satisfies
\begin{equation}\label{eq:app-upgrade}
 L_\pi(J)\le \sum_{e\in E(G/\pi)}c'_e\sum_{Y:e(Y)=e}(b_Y-r_Y).
\end{equation}
The left side is independent of the chosen value of $M_K$, so we may
average the right side over $M_K$.

Consider $Y:u\to v$. Let $X=(S_u,T_u^-)$ and $Z=(S_v,T_v^-)$, where
$S_w$ lists the messages in $M_J$ originating at $w$ and $T_w^-$ is the
earlier transcript at $w$. Given $X$, the cut rectangle property at $u$
makes its private input independent of all other nodes' inputs. Those
inputs and $T_u^-$ determine the earlier events outside $u$. Thus
$Y$ is conditionally independent of $(M_J,P_Y)$ given $X$. Likewise,
given $Z$, the private input at $v$ is independent of $Y$. Thus
$b_Y=H(Y\mid Z)$. Since $X,Z$ are functions of $(M_J,P_Y)$,
$r_Y=H(Y\mid X)=H(Y\mid X,Z)$, giving
\begin{equation}\label{eq:app-simulation-rate}
 b_Y-r_Y=H(Y\mid Z)-H(Y\mid X)=I(X;Y\mid Z)\ge0.
\end{equation}

For $N$ independent copies, simulate the channel from $X$ to $Y$ with
classical side information $Z$ at the receiver. By Luo and Devetak's
feedback simulation theorem~\cite{luo2009},
fresh shared randomness allows both endpoints to obtain the output at
communication rate $I(X;Y)-I(Y;Z)=I(X;Y\mid Z)$, up to vanishing overhead.
The sender's output has the correct joint law with $X^N$ up to vanishing
total variation, and the receiver's output agrees with it with probability
tending to one. The sender uses only $X^N$ and fresh randomness.
Consequently the same approximation holds jointly with $(M_J,P_Y)^N$,
by adjoining its conditional law given $X^N$. Simulate the events in
order, retaining each endpoint's copy. Total variation contracts under
each simulation step, so the errors over the fixed finite schedule add
to $o(1)$. In the zero-error protocol on $G/\pi$, the cut rectangle
property implies that the transcript at each destination block alone
determines the retained messages destined for that block. The simulated
transcripts therefore recover all retained message sequences with vanishing error.

To send uniform indices at rates approaching the entropies, draw an
independent codebook for each $i\in J$, with codewords sampled
independently from $P_{M_i}^{\otimes N}$. Averaged over the codebooks,
the selected words have exactly the product law used above. At any rate
below $H(M_i)$, a typical selected word coincides with another entry with
vanishing probability by the union bound. Constant messages need one entry.
We can thus fix the codebooks and random tapes so that the average error $\delta_N$ tends to zero. Fix $\varepsilon>0$ and set $u_e=\sum_{Y:e(Y)=e}(b_Y-r_Y)+\varepsilon$. For all sufficiently large $N$, both directions of each edge $e$ together use at most $Nu_e$ bits.

To meet the per-round constraints of Langberg and Effros~\cite[Sec.~II-A]{langberg2021}, let $q\ge1$ be the fixed number of simulation steps, allowing an idle step if necessary. Start one of $m$ independent simulations in each of the first $m$ rounds and advance each active simulation by one step per round. Each step occurs at most once per round, so the product of the two directional alphabet sizes on $e$ is at most $\lfloor 2^{Nu_e}\rfloor$ in every round. With inner block length $N$ and $m+q-1$ rounds, the rates are multiplied by $m/(m+q-1)$ and the probability of any error is at most $m\delta_N$. If smaller message alphabets are required, averaging over independently chosen uniform subsets gives a choice with no greater average error.

Let $N$ tend to infinity for fixed $m$, then let $m$ tend to infinity. By~\cite[Corollary~2]{langberg2021}, zero-error codes approach the target rates at the same capacities $u_e$. Sending the symbols of each round sequentially gives a protocol in our model with block length equal to the product of the two block lengths. Thus $L_\pi(J)\le\sum_e c'_e u_e$. Letting $\varepsilon$ tend to zero proves~\eqref{eq:app-upgrade}.

\subsection{Local and Public Transcripts}\label{app:public}
Let $S_v$ be the initial input at $v$ and $T$ the transcript of the whole network. The following comparison applies to any fixed prefix, since it uses no decoding condition. Take $X_v=T_v$ and select every transmission. In the chain rule for $H(T_v\mid S_v,Z)$, outgoing symbols contribute zero and each incoming symbol contributes $H(Y\mid V_Y,Z)$. Since the local transcripts jointly determine $T$ and conversely, rearranging~\eqref{eq:record} gives the second inequality in
\[
 \sum_v I(S_v;T\mid Z)
 \ \ge\ \sum_v I(S_v;T_v\mid Z)
 \ \ge\ H(T\mid Z).
\]
The first follows by data processing. To compare the two outer terms, make every transmission public and let each node ignore symbols it would not receive. For $n\ge2$ nodes, the fractional partition consisting of the complements of the singletons, each with weight $1/(n-1)$, gives $\sum_v H(T\mid S_v,Z)\le(n-1)H(T\mid Z)$ by Csisz{\'a}r and Narayan~\cite[App.~B, (B11)]{csiszar2008channel}. This is precisely the comparison of the outer terms.

For a strict first inequality, let nodes 1 and 3 hold independent fair bits $A$ and $B$ and node 2 have constant input. Stop after node 1 sends $A$ to node 2. Given $Z=A\oplus B$, the public transcript reveals $B$ but $T_3$ is empty. The three terms are $2$, $1$, and $1$ bits.

\subsection{Proof of the Bound for Two Edge-Disjoint Cuts}\label{sec:layers}
\begin{proof}[Proof of Corollary~\ref{cor:cuts}]
Write $F_j=\delta(S_j)$. Disjointness gives $F=\delta(S_1\triangle S_2)$, so $Q$ is bipartite. Simulate the protocol on $Q$, keeping messages whose endpoints coincide as independent local inputs. Count only sessions with distinct endpoints. In each component choose a root at an endpoint of the long pair if there is one, and otherwise choose any root. Let $r(v)$ be the distance of $v$ from its root. Each edge joins consecutive layers. Denote the transcript across the cut separating layers $0,\ldots,j$ from the rest by $P_j$.

The layer difference equals the demand distance except within a layer. Each within-layer demand has distance two. We count one unit per bit at its receiver and one in the cut transcripts. Let $L$ collect the messages within layers and $D_v$ those in $L$ demanded at $v$. For a transmission $Y$ to $v$ across cut $j$, let $R_Y$ be the initial inputs on the receiving side and $P_j^-$ the preceding cut transcript. Together these determine both $V_Y$ and $D_v$, since all sources of $D_v$ are on the receiving side. Thus
\[
 H(Y\mid V_Y)\ge I(Y;D_v\mid V_Y)+H(Y\mid R_Y,P_j^-).
\]
Summing the first term by receiver gives $H(L)$, as in~\eqref{eq:twohops}. Summing the second term by cut gives $\sum_j H(P_j)$ by equality in~\eqref{eq:cutchain}. Each receiver knows all previous transmissions on the same edge, so
\begin{equation}\label{eq:layercharge}
 \sum_{e\in F} H(T_e)\ge\sum_Y H(Y\mid V_Y)\ge H(L)+\sum_j H(P_j).
\end{equation}

For the second copy of $H(L)$, let $B$ collect the messages between layers and $W_j$ the messages separated by cut $j$. By Corollary~\ref{cor:crypto}, $P_j$ determines $W_j$. Since $W_j$ is part of $B$,
\begin{align*}
 \sum_j H(P_j)&\ge\sum_j H(W_j)+H((P_j)_j\mid B)\\
 &\ge\sum_i |r(s_i)-r(t_i)|H(M_i)+H(L).
\end{align*}
Indeed, the joint record contains every edge transcript. Applying Corollary~\ref{cor:crypto} at each singleton cut recovers $L$, which is independent of $B$. Each message between layers occurs in exactly as many $W_j$ as its layer difference. Combining this with~\eqref{eq:layercharge} counts each within-layer bit twice. These demands have distance two. All other demands have distance equal to their layer difference, including the possible long pair rooted at one endpoint. This proves~\eqref{eq:yin} by $H(T_{uv})\le H(Y_{uv})+H(Y_{vu})$.
\end{proof}

\subsection{Path Transfer and Session Dominance}\label{app:pairs}

Given a positive metric $d$, retain the edges that admit no replacement by a path of equal price and the demand pairs that admit no further extension along a shortest path. The sets introduced in Section~\ref{sec:remaining} are
\begin{align}
E_d&=\{uv:d(u,v)<d(u,w)+d(w,v)\text{ for all }w\ne u,v\},\label{eq:irreducible}\\
D_d&=\{uv:d(u,v)+d(u,w)>d(v,w),\nonumber\\[-1mm]
&\hspace{25mm}d(u,v)+d(v,w)>d(u,w)\text{ for all }w\ne u,v\}.\label{eq:maxpairs}
\end{align}
The strict triangle inequalities in $E_d$ exclude replaceable edges. Those in $D_d$ exclude either endpoint from lying between the other endpoint and a third vertex. Because $d$ has finitely many positive values, both the successive edge replacements and the successive demand extensions terminate. The graph $(V,E_d)$ retains metric $d$, and every original demand $s\to t$ extends to some $ab\in D_d$ with
\[
d(a,b)=d(a,s)+d(s,t)+d(t,b).
\]

This extension property characterizes the extremal graph of a positive metric in the sense of Karzanov~\cite[eq.~(5)]{karzanov1990}. Indeed, any collection of pairs with this property must contain every pair in $D_d$, since such a pair has no proper extension. Thus $(V,D_d)$ is the unique minimal graph with this property. See also Hirai~\cite[Lemma~2.5]{hirai2010}.

Replacing an edge by a path preserves coding feasibility when the capacity of that edge is added along the path~\cite{langberg2021}. The transfer lemma of Liu et al.~\cite[Lemma~2]{liu2026metric} uses this operation for unit graph metrics. Here we relay each symbol on a replaced edge along a path of equal total price, preserving the transmission order. Subadditivity of entropy on each retained edge ensures that this weighted replacement does not increase cost. It introduces no new vertices.

It now suffices to prove the cost inequality for both directions of the pairs in $D_d$. Several original sessions may extend to the same pair. For $j=\{u_j,v_j\}$, group their messages by direction as $M_j^+$ and $M_j^-$ and put $K_j=(M_j^+,M_j^-)$. For a single protocol, write $r_j^+=H(M_j^+)$, $r_j^-=H(M_j^-)$, and $R_j=H(K_j)=r_j^++r_j^-$. Independence gives the last equality. The two sources remain distinct, so constraints involving source locations continue to use the two directions separately.

\section{Computing and Extending the Contraction Bound}\label{app:contraction}
\subsection{Minimum Cut for a Four-Node Path}\label{app:auxexample}
\begin{figure}[!htbp]
\centering
\begin{tikzpicture}[x=1cm,y=1cm,>=stealth,
  vertex/.style={circle,draw,minimum size=6.6mm,inner sep=1pt,font=\small},
  merged/.style={draw,rounded corners=3.3mm,minimum height=6.6mm,
    minimum width=1.95cm,inner sep=1pt,font=\small},
  shared/.style={blue!75!black,line width=1.15pt},
  cutpos/.style={circle,draw,inner sep=1pt,minimum size=7mm},
  chosen/.style={cutpos,fill=teal!17},
  cutarc/.style={->,semithick},
  loss/.style={->,dashed,very thick,orange!65!black},
  cost/.style={fill=white,inner sep=1.2pt,font=\small,text=black}]
\node at (0,1.36) {$G$};
\node at (0,0) {$G_R$};
\node at (0,-1.36) {$G_L$};
\foreach \i in {1,2,3,4} {
  \node[vertex] (p\i) at ({1.3*\i},1.36) {$\i$};
}
\draw[semithick] (p1)--(p2) (p3)--(p4);
\draw[shared] (p2)--(p3);
\node[merged] (r12) at (1.95,0) {$\{1,2\}$};
\node[vertex] (r3) at (3.9,0) {$3$};
\node[vertex] (r4) at (5.2,0) {$4$};
\draw[shared] (r12)--(r3);
\draw[semithick] (r3)--(r4);
\node[vertex] (l1) at (1.3,-1.36) {$1$};
\node[vertex] (l2) at (2.6,-1.36) {$2$};
\node[merged] (l34) at (4.55,-1.36) {$\{3,4\}$};
\draw[semithick] (l1)--(l2);
\draw[shared] (l2)--(l34);
\draw[black!35,thin] (6.18,1.80)--(6.18,-1.80);
\node[chosen] (S) at (7.15,0) {$S$};
\node[cutpos] (T) at (14.65,0) {$T$};
\node[cutpos] (a) at (10.20,1.62) {$a$};
\node[chosen] (b) at (9.15,.69) {$b$};
\node[chosen] (c) at (12.65,.69) {$c$};
\node[cutpos] (d) at (9.15,-.69) {$d$};
\node[cutpos] (e) at (12.65,-.69) {$e$};
\node[chosen] (f) at (11.60,-1.62) {$f$};
\draw[cutarc] (S) -- node[cost] {$2$} (b);
\draw[cutarc] (b) -- node[cost] {$6$} (c);
\draw[loss] (c) -- node[cost] {$1$} (T);
\draw[loss] (S) -- node[cost] {$1$} (d);
\draw[cutarc] (d) -- node[cost] {$6$} (e);
\draw[cutarc] (e) -- node[cost] {$2$} (T);
\draw[cutarc] (a) -- node[cost] {$6$} (b);
\draw[cutarc] (e) -- node[cost] {$6$} (f);
\draw[cutarc] (S) to[out=-68,in=180] node[cost] {$2$} (f);
\draw[cutarc] (a) to[out=0,in=112] node[cost] {$2$} (T);
\end{tikzpicture}
\caption{The four-node path and its two contractions (left) and the auxiliary graph for $1\to4$ (right). Both contractions retain the blue edge. Shaded nodes lie on the source side and the two dashed arcs form a minimum cut.}
\label{fig:auxcut}
\end{figure}
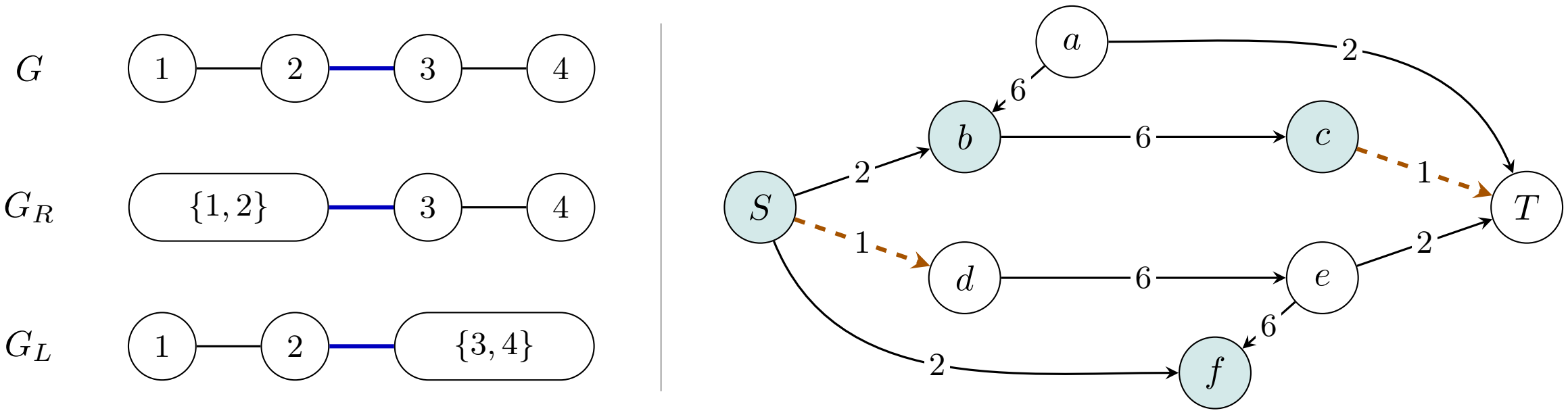

In Fig.~\ref{fig:auxcut} all edges have unit price. Merging nodes $1,2$ or nodes $3,4$ leaves two hops for session $1\to4$. Both contractions count the middle edge $\{2,3\}$. A separation on that edge contributes at most one hop in isolation, so $W_i=2+1+2=5$. Write $(a,b),(c,d),(e,f)$ for the input and output positions of $G_R$, the separation, and $G_L$, respectively. On $2\to3$, start with the original edge and pair each output with the next input in this order, giving $b\le c$ and $d\le e$. Reverse the order on $3\to2$. The minimum cut has capacity $\kappa_i=2$. Thus $\beta_i^{\max}=5-2=3$. Each contraction counts two hops and the separation subtracts the shared hop.

\subsection{Intersection and Union}
Deleting two edge sets together may separate a pair that neither set separates alone. To use their union, write $R(F)$ for the collection of terms $(d,F)$ for both directions of every edge in $F$. An operation takes $R(F_1),R(F_2)$ at positions $a,b$ and supplies $R(F_1\cap F_2),R(F_1\cup F_2)$ at $c,d'$, respectively. All terms have the same positive weight. The operation contributes zero to each session.

Choose $P,Q\subseteq V$ once per operation. For each session $s\to t$, impose
\[
 \begin{array}{c|ccc}
 s\in P\ \text{or}\ t\in Q & b\le a & c=b & d'=a\\
 \text{otherwise} & a\le b & c=a & d'=b .
 \end{array}
\]
Thus $c=\min(a,b)$ and $d'=\max(a,b)$. The given message sets at the outputs are the intersection and union of those at the inputs. These constraints use only comparisons between bits, so the minimum cut construction is unchanged.

Theorem~\ref{thm:contraction} still holds with this operation. Indeed, $U(F,K)=H(T_F,M_K)-r(K)$ is submodular on the disjoint union of edges and sessions, since joint entropy is submodular and $r(K)$ is modular. For $A=(F_1,K_a)$ and $B=(F_2,K_b)$, taking intersections and unions coordinatewise gives
\begin{equation}\label{eq:pair-submod}
 U(A)+U(B)\ge U(A\cap B)+U(A\cup B).
\end{equation}
This is exactly the required comparison between the total input and output values before multiplication by the common weight.

\subsection{Optimizing the Combination}\label{sec:comparison}
The minimum cuts optimize the coefficients for a fixed construction. To choose the construction as well, combine messages with identical ordered endpoints and use the following linear program.

\begin{proposition}\label{prop:comparison}
Fix the rates, original prices, and a finite family of contractions with specified prices and valid linear lower bounds. For each direction $d$, introduce a nonnegative variable $q_d(F,K)$ for each distinct state $(H_0,D)$ in~\eqref{eq:component-form}. Require monotonicity under inclusion in both coordinates and zero value when $D=\varnothing$. Define $U$ by summing these variables as in~\eqref{eq:pair-record}. Impose~\eqref{eq:pair-recovery}, \eqref{eq:pair-submod}, and the lower bound $\sum_{i\in J}\alpha_i r_i$ on the left side of~\eqref{eq:pair-local} for all admissible sets. Then
\begin{equation}\label{eq:comparison}
 \max_{\text{constructions}}\ \sum_i (W_i-\kappa_i)r_i
   =\min_q\sum_e\ell_e U(\{e\},\varnothing).
\end{equation}
The maximum allows contractions from the specified family and arbitrary separations and intersection and union operations. For fixed partitions and prices, one may also use $L_\pi(J)$ in the local constraints on the right and allow all valid linear lower bounds on the left.
\end{proposition}
\begin{proof}
The proof of Theorem~\ref{thm:contraction}, including the extension above, applies to every feasible $q$. Thus the maximum is at most the minimum. The linear program is finite with nonnegative objective. A routing protocol for independent messages of the prescribed entropies gives a feasible point by~\eqref{eq:pair-record}.

Before dualizing, omit states with $D=\varnothing$ and retain only elementary instances of~\eqref{eq:pair-submod}, in which each input adds one distinct element to a common set. These inequalities say that the increment from adding an element cannot increase when the base set grows by one element. Iterating this comparison and summing increments gives the general inequality.

Take an optimal dual solution. Its multipliers are nonnegative for inequalities and signed for equalities. Interpret each local constraint as a contraction and each recovery equality as a separation, reversing the separation for a negative multiplier. Use the absolute values of the nonzero multipliers as weights. Temporarily label each position with the given message set from its constraint.

Each elementary submodularity constraint gives an intersection and union operation. If either extra element is an edge, order the nested message sets by inclusion and take $P=Q=\varnothing$. If both are sessions, their ordered endpoints differ. When their sources differ, put just the first source in $P$ and leave $Q$ empty. Otherwise put just the first destination in $Q$ and leave $P$ empty. Only the two extra sessions have unequal input bits, so the required orders hold.

For each direction, a monotonicity constraint transfers weight from a larger state to a smaller one. The dual coefficient identities balance initial terms, operation outputs and incoming transfers against operation inputs and outgoing transfers, allowing surplus to be discarded by nonnegativity. Inputs at omitted states may remain unpaired because all messages originating in their components are given. Cancel cycles and decompose the remaining transfers into paths. Pair each supplying term with the input at the other end of its path, allowing paths of length zero. Transitivity of both inclusions gives~\eqref{eq:component-match} and~\eqref{eq:source-match}. The temporary labels thus give feasible bits attaining the dual value. Optimizing the bits by minimum cuts can only increase the value. Strong duality proves~\eqref{eq:comparison}.

Finally, let $L(x)$ be the infimum of the asymptotic coding costs on a fixed priced contraction at rates $x$ for the sessions with distinct endpoint blocks. Routing, restriction and time sharing give finiteness, monotonicity, positive homogeneity and subadditivity. Hence $x\mapsto L(x^+)$ is sublinear on the full vector space. At the vector equal to $r_i$ on $J$ and zero elsewhere, a supporting linear functional attains $L_\pi(J)$ and is dominated everywhere by this sublinear function. Testing negative coordinate vectors shows that its coefficients are nonnegative. One such linear lower bound for each of the finitely many $J$ suffices.
\end{proof}

\subsection{Relation to Known Bounds}\label{sec:knownbounds}
A single separation on a cut, with input zero and output one exactly for sessions crossing the cut, gives the cut-set bound. Each direction on the cut is supplied directly by the original edge, priced at one. All other edges have price zero.

For the unit-price bound~\eqref{eq:twohops}, work in a connected graph with unit edge prices. For each node $v$ use a separation on $\delta\{v\}$ with input $p_v$ and output $q_v$. For each direction $x\to y$, the original edge supplies the input at $y$. Leave the input at $x$ unpaired and use the output at $y$ to supply a final separation on the full edge set.

For $s\to t$, set $p_v=q_v=\ind\{v=s\}$, then change $q_t$ to one if $s,t$ are nonadjacent. The final separation has input zero and output one. The unpaired input requires $p_x=1$ only for $s=x$. The final input also has sending component $\{x\}$, and for $s=x$ we have $q_y=0$ since $x,y$ are adjacent. Thus every bit counts once at the final separation and once more at the destination if its endpoints are nonadjacent. This gives~\eqref{eq:twohops} and implies the partition bound~\cite{qureshi2022}, since distinct nodes in an independent set are nonadjacent.

For the inequality of Yin et al.~\cite[Theorem~1]{yin2018}, use the simulated protocol on $Q$ from Appendix~\ref{sec:layers}. In each component insert a separation on each cut between consecutive layers. For $x\to y$, pass the output at $y$ through the unique such cut containing $xy$ before the final separation. Now change $q_t$ to one only for sessions within a layer. Each layer cut has input zero and output one exactly when it separates $s,t$. Set the final input to one exactly when the endpoints lie in different layers.

Deleting the layer cut leaves the component of $x$ disjoint from the layer of $y$. It lies in the component of $x$ after deleting $\delta\{y\}$, and any source in it gives $q_y=0$. Each cut output is at most the final input. Hence a session between layers counts once per intervening cut, and a session within a layer counts once at the destination and once at the final separation. These counts equal the distances in $Q$ by Appendix~\ref{sec:layers}. Now $H(T_{uv})\le H(Y_{uv})+H(Y_{vu})$ gives~\eqref{eq:yin}.

\section{Computer-Assisted Proof for Seven and Eight Nodes}\label{app:finite-check}
Section~\ref{sec:remaining} reduces each remaining metric to the edges and demand pairs in Appendix~\ref{app:pairs}. We first explain how to check a cost certificate for one metric. We then verify that the cases in the induction proof of Theorem~\ref{thm:main} cover all representatives.

\subsection{Checking a Weighted Sum of Transcript Inequalities}\label{sec:weighted-transcripts}
To assign different distance coefficients to different sessions, we combine several inequalities. We select observations in \eqref{eq:record} and add the resulting
inequalities with nonnegative rational weights. This uses the linear framework of Yeung~\cite{yeung1997} with the additional constraints supplied by the protocol.

\emph{Coordinates.}
Appendix~\ref{app:normalization} compresses each transmission in $N$
independent copies at the conditional-entropy rate needed by its receiver.
Write $h(U)=\lim_N H(U^{(N)})/N$ along one common subsequence,
$b_{uv}=h(Y_{uv})$, and let $S_v$ be the sources at $v$. Then
\begin{align}
 h(T_v)&=H(S_v)+\sum_{u:\,uv\in E}b_{uv},\label{eq:normnode}\\
 h(T_{uv})&=b_{uv}+b_{vu}\le H(T_{uv}^{\old}).\label{eq:normedge}
\end{align}
Indeed, the gap between each directional transmission budget and its sum
of reception conditional entropies vanishes after normalization. The local
chain rule gives \eqref{eq:normnode}, since $T_v$ recovers $S_v$.
Here $H(S_v)$ refers to one original copy. In particular, summing
\eqref{eq:normnode} counts each source and each reception once.

\emph{One row of the proof.}
The observations consist of source messages and transcripts. A row with
two observations and $F=\varnothing$ uses ordinary conditional mutual
information. For a row with selected edges, take $Z$ constant and let
$F$ contain all transmissions on those edges. After normalization the
right side of \eqref{eq:record} becomes the sum of $b_{uv}+b_{vu}$
over the selected edges. For $X_v=T_v$ on $A$ and constants elsewhere, select all internal transmissions of $A$. Substituting~\eqref{eq:normnode} gives the normalized counterpart of~\eqref{eq:group} with constant $Z$,
\begin{equation}\label{eq:IO}
 h(T_A)\le\sum_{i:s_i\in A} H(M_i)
        +\sum_{u\notin A,\,v\in A:\,uv\in E} b_{uv}.
\end{equation}

\emph{Identifying equal entropies.}
We apply the recovery rules in Corollaries~\ref{cor:io} and~\ref{cor:crypto}. Known inputs and incoming transcripts of a component determine its internal and outgoing transmissions. After deleting edges whose two-way transcripts are known, we recover the messages between distinct remaining components. Iterating these steps adds only determined variables. A node transcript supplies
all its incident edge transcripts. The compressed protocols have
vanishing error, so the normalized recovery losses vanish by Fano's
inequality. Independence gives $h(K_J)=\sum_{j\in J}R_j$.
Following the use of network symmetries in entropy bounds~\cite{apte2015}, we average coordinates over permutations preserving $d$ when convenient.
Each permuted inequality is valid, and the target is invariant under
such permutations. This averaging requires no symmetry of the rates
in the original protocol.

A certificate lists the observations, conditioning variables, selected
edges and rational multiplier of each row. The checker verifies recovery
at both endpoints of every selected edge and checks that every multiplier
is nonnegative. After the above substitutions, it tests whether the
weighted sum of left sides minus right sides equals
\begin{equation}\label{eq:certidentity}
 \sum_{uv\in E_d}d(u,v)(b_{uv}+b_{vu})
       -\sum_j d(u_j,v_j)R_j .
\end{equation}
All coefficients are compared as exact fractions. If the identity holds,
\eqref{eq:certidentity} is nonnegative by Lemma~\ref{lem:records}.
Equation~\eqref{eq:normedge} then proves the desired lower bound for
the original protocol.

\subsection{Verification of the Seven- and Eight-Node Cases}\label{app:coverage}

Table~\ref{tab:coverage} summarizes the cases in the induction in Section~\ref{sec:induction}.

\begin{table}[!htbp]
\centering
\caption{Each representative is counted at the first applicable step.}
\label{tab:coverage}
\begin{tabular}{lrr}
\hline
Argument & Seven nodes & Eight nodes\\\hline
Contraction by Lemma~\ref{lem:merge} & 37 & 1,394\\
Transcript inequality, applied in transmission order & 3 & 207\\
Transcript inequality, applied to complete records & 6 & 2,317\\\hline
Total & 46 & 3,918\\\hline
\end{tabular}
\end{table}

First test \eqref{eq:equaloutside}. All remaining representatives are
positive metrics. For these, use Section~\ref{sec:remaining} to retain the
edges $E_d$ and maximal pairs $D_d$. If all retained edges have the same
price $a$ and every maximal pair has distance $2a$, apply
\eqref{eq:twohops}. Otherwise check the exact sum in
\eqref{eq:certidentity}. Both uses of Lemma~\ref{lem:records} allow any
number of sessions in either direction on each maximal pair.

For completeness the program verifies the triangle inequalities and
checks that the tight ones have rank $\binom n2-1$. A nonzero minor
modulo a prime gives the required lower bound on rational rank, and the
distance vector lies in the kernel. The program checks that no two
representatives agree under relabeling and that the orbit sizes
$n!/|\Aut(d)|$ sum to the published ray counts.

All 305 rows of the six seven-node certificates are instances of $I(X;Y\mid Z)\ge0$. Eight-node representatives 2149 and 2217 each have nine maximal pairs. Their certificates use 676 and 1,075 ordinary conditional mutual information inequalities, respectively, directly on all nine pairs.

Appendix~\ref{app:artifact} describes how the Lean proof of Theorem~\ref{thm:main} uses these cases. Appendix~\ref{app:repro} links to the code and proof data.

\section{Proof of the Communication Cost Lower Bound on \texorpdfstring{$\Gamma_{3,3}$}{Γ(3,3)}}\label{app:gamma-check}

To prove Theorem~\ref{thm:gamma}, it suffices to show that sessions on the six maximal pairs with total source entropy six require communication cost at least 24. Write $h$ for the normalized entropy in Appendix~\ref{sec:weighted-transcripts}.

Permuting the three vertices in $A$ and in $B$ independently, and allowing the two sides to be exchanged, gives 72 distance-preserving transformations, forming $(S_3\times S_3)\rtimes C_2$. These transformations map any of the twelve directed maximal demands to any other. The bound is immediate if the total source entropy is zero. Otherwise, symmetrize and normalize the total source entropy to six. Each unordered-pair message tuple then has entropy one, with each direction having entropy $1/2$. Let $a,b,c,d$ be directed transcript entropies for terminal-to-$X$, $X$-to-terminal, center-to-$X$, and $X$-to-center edges, respectively. The normalized cost is
\[
C=18(a+b)+9(c+d),\qquad C-\sum_vh(T_v)=-6.
\]
For the following five node sets, the right column bounds the joint transcript entropy of the set by the input--output inequality:
\[
\begin{array}{ll}
\{a_0\}:&1+3b,\\
\{x_{00}\}:&2a+c,\\
\{a_0,x_{00}\}:&1+a+2b+c,\\
\{a_0,o,x_{00},x_{01},x_{02}\}:&1+3a+6d,\\
\{a_0,b_0,o,x_{00},x_{01},x_{02},x_{10},x_{20}\}:&2+4a+4d.
\end{array}
\]
Each follows from \eqref{eq:IO} by adding the entropies of source messages inside the set and directed transmissions entering it.

One additional identity in this application comes from the rectangle
property~\cite[Lemma~6]{tyagi2015}. Observe the transcripts of a set of nodes and remove these
nodes. All messages between distinct remaining components are recovered.
Let $Z$ consist of the observed transcripts and the known and recovered
messages. Once the boundary transcripts are fixed, consistency places
separate restrictions on the inputs of each component. Thus the remaining
input groups $K_{Q_j}$ are conditionally independent given $Z$. Hence $\sum_j h(K_{Q_j}\mid Z)=h(K_{\all}\mid Z)$,
where $K_{\all}$ contains all source bundles. The identity persists
after normalization because the recovery losses vanish as in Appendix~\ref{sec:weighted-transcripts}.

Using this identity, the source and normalization identities, and the
72 symmetries, the exact sum of conditional mutual information inequalities,
entropy bounds and the five inequalities above gives
\[
18(a+b)+9(c+d)\ge24.
\]

By~\eqref{eq:normedge}, the sum of the joint edge transcript entropies in the original protocol is also at least 24 in these units. The proof data linked in Appendix~\ref{app:repro} include all coefficients and entropy coordinates.

\section{Formalization in Lean 4}\label{app:artifact}

We formalize the transcript inequality (Lemma~\ref{lem:records}), the general contraction bound (Theorem~\ref{thm:contraction}), routing optimality for at most eight coding nodes (Theorem~\ref{thm:main}), and the cost lower bound on $\Gamma_{3,3}$ (Theorem~\ref{thm:gamma}) in Lean~4.24.0~\cite{lean4}.

\subsection{The Transcript Inequality and the Contraction Bound}
Starting from the definition of Shannon entropy on a finite probability space, we prove~\eqref{eq:record} for an arbitrary common condition $Z$ and any set $F$ of transmissions satisfying the recovery conditions of Lemma~\ref{lem:records}. The receiver's view before a selected transmission includes its entire local history, even when earlier transmissions lie outside $F$.

For Theorem~\ref{thm:contraction}, the linear cost bound on each contracted graph need only hold for finite zero-error protocols. Lean extends this bound to the closure of the zero-error achievable rates. The simulation in Appendix~\ref{app:innovation-upgrade}, however, gives protocols with vanishing average error. We therefore use one direction of the equivalence of Langberg and Effros~\cite[Corollary~2]{langberg2021} as an explicit hypothesis. In the model of Section~\ref{sec:model}, at fixed strictly positive link capacities, every rate vector achievable with vanishing average error belongs to the closure of the zero-error achievable rates at the same capacities.

We increase each link budget by $\varepsilon>0$. Lean proves that the simulated protocols meet these budgets for all sufficiently large block lengths. The capacity inclusion then lets us apply the cost bound at the increased budgets. The extra cost is at most $\varepsilon$ times the sum of the link prices. Letting $\varepsilon$ tend to zero gives the joint transcript entropy bound~\eqref{eq:contraction} and its rate version even when some original budgets are zero.

\subsection{From Metric Representatives to Fractional Routing}
The proof of Theorem~\ref{thm:main} uses the same capacity inclusion and three further results as explicit hypotheses. The induction starts with the theorem of Yin et al.~\cite[Corollaries~2 and~4]{yin2018} that fractional routing is optimal with at most six coding nodes and arbitrarily many forwarding nodes. For each $n\in\{7,8\}$, we use the fact that the relabelings of the listed representatives generate $\MET_n$ by nonnegative linear combinations~\cite{deza1996,deza2003,deza2018}.

The Lean kernel checks a proof for each of the 46 seven-node and 3,918 eight-node representatives in Table~\ref{tab:coverage}. Each proof establishes a cost bound for every protocol satisfying source independence, local encoding, and zero-error decoding. We use contraction for 1,431 representatives and the two-hop bound~\eqref{eq:twohops} for 210. Each of the remaining 2,323 representatives has an entropy certificate.

For the entropy certificates, Lean extends the entropy function to a polymatroid rank function and directly proves the normalization identities in~\eqref{eq:normnode} and~\eqref{eq:normedge}. Each transmission $Y_t$ corresponds to a new symbol of rank $H(Y_t\mid V_t)$, where $V_t$ is the receiver's view just before $Y_t$. At every step the original and new local histories determine each other under the extended rank function. Lean proves the inequalities and recovery identities used in each certificate. After clearing denominators, the kernel checks the weighted sum in~\eqref{eq:certidentity} by exact integer arithmetic.

To pass from the coding nodes to the physical network, restrict any semimetric $d$ on $V$ to the coding nodes. By the triangle inequality, the distance between two coding nodes is at most the sum of the distances along any forwarding path joining them. Applying the bounds for the representatives and taking nonnegative linear combinations gives, for every achievable rate vector $r$,
\[
  \sum_{i=1}^k d(s_i,t_i)r_i
  \le \sum_{e=uv\in E} d(u,v)c_e .
\]
Lean proves that if these inequalities hold for every $d$, then a fractional routing on simple paths achieves $r$. Conversely, it constructs zero-error protocols whose rates approach the rates of any such routing. This proves equality of the two capacity regions.

\subsection{The Cost Lower Bound on \texorpdfstring{$\Gamma_{3,3}$}{Γ(3,3)}}
For Theorem~\ref{thm:gamma}, Lean proves the reduction from arbitrary independent demands to the six maximal pairs, the symmetry argument, and the conditional independence relations used in Appendix~\ref{app:gamma-check}. The kernel checks the certificate by exact integer arithmetic after clearing denominators. The cost of each undirected edge is the joint entropy of the original transcripts in both directions. The proof is independent of all four external results above.

\section{Code and Proof Data}\label{app:repro}
The repository \url{https://github.com/rtyu-1/8-node-lean} contains the Lean proofs described in Appendix~\ref{app:artifact}, the entropy certificates for Table~\ref{tab:coverage}, and the certificate and independent checker for the bound on $\Gamma_{3,3}$ in Appendix~\ref{app:gamma-check}.

\bibliographystyle{IEEEtran}
\begingroup
\linespread{1.00}\selectfont
\bibliography{references}
\endgroup
\end{document}